\documentclass[conference]{IEEEtran}
\IEEEoverridecommandlockouts
\usepackage{cite}
\usepackage{amsmath,amssymb,amsfonts}
\usepackage{algorithmic}
\usepackage{graphicx}
\usepackage{subcaption}
\usepackage{textcomp}
\usepackage[dvipsnames]{xcolor}
\usepackage{booktabs}
\usepackage{float}
\usepackage{xurl}
\usepackage{annotate-equations}
\makeatletter
\@namedef{EA@near@left}{east}\@namedef{EA@far@left}{west}
\@namedef{EA@near@right}{west}\@namedef{EA@far@right}{east}
\newcommand{\annotatesplit}[5][1.6em]{%
  \begin{tikzpicture}[overlay,remember picture,>=stealth]
    \coordinate (EAelbow) at ([yshift=-#1]#3.south);
    \node[font=\eqnannotationfont, color=\usevalue{#3}!85, align=left,
          inner xsep=2pt, inner ysep=0pt, anchor=\@nameuse{EA@near@#2}]
          (EAlabel) at (EAelbow) {#4\strut\\[2pt]#5\strut};
    \draw[<-, color=\usevalue{#3}] (#3.south) -- (EAelbow)
          -- (EAlabel.\@nameuse{EA@far@#2} |- EAelbow);
  \end{tikzpicture}%
  \def\EA@drop{#1}%
  \@ifnextchar\annotatesplit{}{\@ifnextchar\par
    {\rule{0pt}{\dimexpr\EA@drop+0.4em\relax}}%
    {\rule{0pt}{\dimexpr\EA@drop+1.6em\relax}}}%
}
\makeatother
\usepackage{enumitem}
\usepackage{etoolbox}
\newcommand\EAarrowshift{0pt}
\pgfkeys{/eqnannotate/arrow shift/.code={\renewcommand\EAarrowshift{#1}}}
\expandafter\patchcmd\csname\string\annotate\endcsname
  {(\EAmark.\EAmarkanchor)}{([xshift=\EAarrowshift]\EAmark.\EAmarkanchor)}
  {}{\PackageWarning{paper}{Could not patch \string\annotate\space for arrow shift}}
\usepackage[most]{tcolorbox}

\definecolor{pssgVermillion}{HTML}{D55E00}
\definecolor{pssgBlue}{HTML}{0072B2}
\definecolor{pssgGreen}{HTML}{009E73}
\definecolor{pssgPurple}{HTML}{800080}
\definecolor{pssgPink}{HTML}{CC79A7}
\definecolor{pssgOrange}{HTML}{E69F00}
\definecolor{pssgSky}{HTML}{56B4E9}

\definecolor{observationBorder}{RGB}{63,90,126}
\definecolor{observationBackground}{RGB}{228,244,247}

\newcommand{\oref}[1]{Obs.~\ref{obs:#1}}
\newtcolorbox[auto counter]{observation}[2][]{%
    label={#2},
    enhanced,
    colback=observationBackground,
    colframe=observationBorder,
    coltext=black,
    colbacktitle=observationBorder!20!observationBackground,
    coltitle=black,
    fonttitle=\bfseries,
    title={Observation~\thetcbcounter\if\relax\detokenize{#1}\relax\else~#1\fi},
    detach title,
    before upper={{\bfseries\tcbtitle.}\ },
    boxrule=0.6pt,
    arc=2pt,
    left=4pt, right=4pt, top=3pt, bottom=3pt, boxsep=2pt,
    before skip=8pt, after skip=8pt,
    toptitle=1pt, bottomtitle=1pt,
}
\definecolor{hypothesisBorder}{RGB}{140,94,44}
\definecolor{hypothesisBackground}{RGB}{252,244,232}

\newtcolorbox{hypothesis}[2]{%
    enhanced,
    colback=hypothesisBackground,
    colframe=hypothesisBorder,
    coltext=black,
    colbacktitle=hypothesisBorder!20!hypothesisBackground,
    coltitle=black,
    fonttitle=\bfseries,
    title={Hypothesis~H#1.\if\relax\detokenize{#2}\relax\else~#2\fi},
    boxrule=0.6pt,
    arc=2pt,
    left=4pt, right=4pt, top=3pt, bottom=3pt, boxsep=2pt,
    before skip=8pt, after skip=8pt,
    toptitle=1pt, bottomtitle=1pt,
}
\newlist{hypitems}{enumerate}{1}
\setlist[hypitems]{leftmargin=1.5em, itemsep=1pt, topsep=2pt, parsep=0pt,
                   label=\alph*)}

\def\BibTeX{{\rm B\kern-.05em{\sc i\kern-.025em b}\kern-.08em
    T\kern-.1667em\lower.7ex\hbox{E}\kern-.125emX}}

\newcommand{\pTP}{TP}
\newcommand{\pDP}{DP}
\newcommand{\pTPPP}{TP+PP}
\newcommand{\pTPDP}{TP+DP}
\newcommand{\pTPPPDP}{TP+PP+DP}
\newcommand{\pTPDPup}{TP+DP$^{\uparrow}$}
\newcommand{\pTPupDP}{TP$^{\uparrow}$+DP}
\newcommand{\sref}[1]{\S\ref{#1}}
\newcommand{\kvcap}{\mathit{KV}_{\mathrm{cap}}}
\newcommand{\nres}{N_{\mathrm{run}}}
\newcommand{\nwait}{N_{\mathrm{q}}}
\newcommand{\nburst}{N_{\mathrm{b}}}

\begin{document}

\title{Evaluating Parallelism Strategies in LLM Inference via Performance Modeling and Benchmarking}

\author{\IEEEauthorblockN{Prajwal Singhania\textsuperscript{*}\textsuperscript{,1},
Emir Gencer\textsuperscript{*},
Abhinav Bhatele\textsuperscript{2}}
\IEEEauthorblockA{\textit{Department of Computer Science, University of Maryland, College Park, USA} \\
Email: \textsuperscript{1}prajwal@umd.edu, \textsuperscript{2}bhatele@cs.umd.edu}
}

\maketitle
{\renewcommand{\thefootnote}{*}%
\footnotetext{Equal contribution authors.}}

\begin{abstract}
Large language models (LLMs) are increasingly important for agentic and
scientific computing workflows. With large open-weight models exceeding the
aggregate HBM capacity of a single GPU-based node, inference deployments often
span multiple nodes over heterogeneous interconnects. Choosing the appropriate
parallelization strategy is crucial for efficient hardware utilization and
optimal performance. However, this is challenging because the configuration
space grows combinatorially and the compute, memory, and communication
bottlenecks vary across inference phases, workloads, and model
architectures. Consequently, multi-node inference performance remains poorly
characterized on current-generation HPC systems. Our work addresses this gap by
conducting a large-scale empirical study of multi-node LLM inference on two
TOP500 supercomputers. Using vLLM, we evaluate combinations of tensor,
pipeline, data, and expert parallelism for dense and mixture-of-experts models
across a range of workloads. We develop a performance model based on KV-cache
capacity and communication costs to explain the empirical trends. The results
reveal the key throughput and latency bottlenecks, which we distill into
observations that guide HPC and ML researchers deploying LLM inference.

\end{abstract}

\section{Introduction}
\label{sec:intro}
Large language models (LLMs) have emerged as a transformative technology,
demonstrating strong capabilities in natural language understanding and complex
multi-step reasoning~\cite{openai2024openaio1card,deepseekai2025r1}. These
advances have enabled a broad range of applications, including conversational
AI, agentic coding, and data-driven scientific discovery. As a result, LLMs are
increasingly being adopted in HPC environments, supporting use cases in
scientific applications~\cite{yin2023forge} and parallel code generation. As
open-weight
models~\cite{grattafiori2024llama3herdmodels,agarwal2025gpt,blakeman2025nvidia,xu2026deepseek,team2026kimi}
grow in capability and adoption, \emph{LLM inference} is becoming an
important workload on HPC systems, and efficient deployment is
critical for maximizing hardware utilization.

The rapid increase in LLM capability stems primarily from growth in the number
of model parameters. For modern LLMs with hundreds of billions of parameters,
the limited memory of a single GPU can no longer hold the full model, so
deployments must distribute it across several GPUs and compute nodes. To enable
distributed inference for such models, the community has proposed several
parallelism strategies, including tensor parallelism (TP)~\cite{megatronlm},
pipeline parallelism (PP)~\cite{huang2019gpipe_nips}, and expert parallelism
(EP)~\cite{singh:ics2023}. In addition, to meet the workload demands, data
parallelism (DP)~\cite{pytorchdist-vldb} distributes the user requests across
GPUs. Each strategy has its own advantages and trade-offs, and in practice,
deployments combine several parallelism strategies to achieve the desired
throughput and latency requirements. 

Choosing the optimal parallelization strategy for scaling LLM inference on an
HPC cluster is challenging because the performance varies significantly with
workload, LLM architecture, and the underlying hardware. HPC clusters are
often heterogeneous, featuring faster intra-node links and slower inter-node
links. This leads to different performance characteristics of each parallelism
strategy within and across nodes. Different workloads also impose distinct
performance requirements: throughput-oriented workloads such as GRPO~\cite{grpo}
rollouts prioritize maximizing token generation rate, while interactive
workloads demand low latency to maintain responsiveness. The number of possible
combinations of parallelism strategies grows with the number of GPUs. While
several studies examine LLM inference deployment, none comprehensively analyze
it across all these dimensions.

To understand the best practices for multi-GPU LLM deployment on supercomputers,
we use vLLM~\cite{woosuk2023vllm} to benchmark the performance of different
parallelism combinations for dense and mixture-of-experts
(MoE)~\cite{og-moe} models. We evaluate thousands of deployment
configurations across three representative workloads and four GPU counts on two
TOP500 systems. We study two models: Llama-3.1-70B (dense) on
\emph{Perlmutter}~\cite{perlmutter} and GPT-OSS-120B (MoE) on
\emph{Alps}~\cite{alps}.

We develop a performance model for LLM inference to understand how different
parallelism strategies affect output throughput and per-request latency. We
compare the model's hypotheses against the empirical trends and distill key
observations to help guide HPC and ML researchers in selecting parallelism
strategies for large-scale LLM deployments. Our evaluations span more than 150,000
GPU hours and provide an at-scale characterization of LLM inference parallelism
strategies. To the best of our knowledge, ours is the first large-scale study to
systematically analyze inference scaling beyond two nodes. The main
contributions of this work are:

\begin{itemize}
\item We conduct a large-scale performance study of vLLM over thousands of
deployment configurations across workloads, GPU counts, and parallelism
strategies for dense and MoE models on two TOP500 systems.

\item We develop a performance model of how LLM inference scales with
each parallelism strategy.

\item We empirically compare how tensor, pipeline, data, and expert parallelism
scale across nodes and affect throughput and latency, and identify and explain
where the measured trends agree with or deviate from our model.

\item We distill our findings into key observations that guide HPC and ML
researchers in selecting parallelism strategies for multi-node LLM deployments.
\end{itemize}

\section{Background}
\label{sec:bg}
In this section, we provide brief background on LLM inference and the
parallelization strategies used to scale it.

\subsection{Basics of LLM Inference}
LLMs comprise a stack of transformer layers~\cite{vaswaniTransformer}, each
containing an attention sub-layer and a feed-forward network (FFN) sub-layer.
During \emph{inference}, a trained model processes an input token sequence and
generates output tokens autoregressively. In dense models,
the same FFN processes every token. In MoE models, the FFN
is replaced by $E$ expert FFNs, and a router sends each token to only $k$ of
them.

Frameworks such as vLLM~\cite{woosuk2023vllm} and SGLang~\cite{sglang} host LLMs
for inference on GPUs as inference servers. Clients interact with the model by
sending \emph{requests} to the server, each containing an input prompt. The
server schedules requests from multiple clients together and returns the
generated output tokens. Once scheduled, a request proceeds in two phases:
\emph{prefill} and \emph{decode}. Prefill processes all prompt tokens in
parallel, stores their attention keys and values in the key-value (KV) cache,
and generates the first output token. It is typically compute-bound. Decode then
generates the remaining tokens autoregressively, reading and extending the KV
cache. It is typically memory-bandwidth-bound.

\subsection{Inference Server Internals}
Inference servers have a scheduler and an execution
engine~\cite{yu2022orca}. With continuous batching, the scheduler forms a token
batch from available requests at each step, and the engine executes one forward
pass on it. Requests arriving at different times can therefore execute
concurrently rather than sequentially. Batches may mix prefill and decode tokens
(\emph{mixed} batches), while long prompts are split into
chunks~\cite{agrawal2024sarathi} to respect a fixed token budget. The scheduler
admits a request only when enough memory is free for its prompt's KV
cache~\cite{woosuk2023vllm}.

\subsection{Parallelization Strategies for LLM Inference}
To fit a model's parameters or meet a workload's KV-cache memory and compute
demands, an inference server distributes the model and requests across multiple
GPUs using tensor (TP), pipeline (PP), data (DP), and, for MoE models, expert
parallelism (EP). The server arranges $G$ GPUs in a three-dimensional grid,
$G=G_{tp} \times G_{pp} \times G_{dp}$. DP divides the GPUs into $G_{dp}$
groups, PP divides each group into $G_{pp}$ stages, and TP shards each stage
across $G_{tp}$ GPUs.

\vspace{0.05cm}
\noindent\textbf{Tensor Parallelism (TP)} shards the parameters of every layer
in a stage across $G_{tp}$ GPUs. Each sub-layer's partial outputs are combined
with an all-reduce.

\vspace{0.05cm}
\noindent\textbf{Pipeline Parallelism (PP)} splits the model at layer
boundaries into $G_{pp}$ stages, with each stage sending its activations to the
next using point-to-point communication. The scheduler keeps approximately
$G_{pp}$ micro-batches in flight so that different stages can process different
micro-batches concurrently.

\vspace{0.05cm}
\noindent\textbf{Data Parallelism (DP)} assigns disjoint sets of requests to the
$G_{dp}$ groups, each with its own scheduler, execution engine, and KV cache.
For dense models, each group holds an independent copy of the model, so the
groups never communicate. When DP is combined with EP for MoE models,
the groups replicate the attention sub-layers but share a sharded pool of
experts, so tokens must be routed between groups.

\vspace{0.05cm}
\noindent\textbf{Expert Parallelism (EP)} puts distinct subsets of the $E$
experts on different GPUs. After top-$k$ routing, token activations are
\emph{dispatched} to the GPUs holding the selected experts and, after expert
computation, the results are \emph{combined}. These operations are implemented
using either all-to-all or all-gatherv/reduce-scatterv collectives. EP distributes 
the experts of each pipeline stage across all $G_{tp}
\times G_{dp}$ GPUs that hold that stage, so the EP degree is $G_{ep} = G_{tp}G_{dp}$.

\section{Benchmarking Methodology}
\label{sec:method}
This section describes the methodology we use to evaluate the performance of
different parallelism strategies for LLM inference across models, workloads, and
GPU counts. 

\subsubsection{Inference Software} 
For our study, we use vLLM~\cite{woosuk2023vllm}, a popular open-source
inference framework that supports TP, PP, DP, and EP. Each benchmark run starts
a fresh vLLM server with the parallelism configuration under test. A separate
CPU thread runs vLLM's command-line benchmarking tool, \texttt{vllm bench
serve}~\cite{vllm-benchmarking}, to send requests to the
server.

\subsubsection{Choice of Models}
We evaluate inference on two models:
Llama-3.1-70B~\cite{grattafiori2024llama3herdmodels} (dense) and
GPT-OSS-120B~\cite{agarwal2025gpt} (MoE), both popular open-weight models of
their type. In \texttt{bfloat16} precision, the weights of either model exceed
the HBM capacity of a single GPU on our systems, so every deployment spans
multiple GPUs. To keep the number of GPU hours tractable, we do not run larger
models, since the parallelism configuration space is already large.

\begin{table}[t]
  \centering
  \caption{Workload characteristics. Input (ISL) and output (OSL) sequence
  lengths are measured in tokens using the Llama tokenizer and reported as
  mean~$\pm$~standard deviation.}
  \label{tab:workloads}
  \resizebox{\columnwidth}{!}{
  \begin{tabular}{lccc}
  \toprule
  \textbf{Workload} & \textbf{ISL} & \textbf{OSL} & \textbf{Concurrency ($C$)}\\
  \midrule
  BurstGPT & $752 \pm 912$   & $354 \pm 293$ & 64, 256, 1024\\
  Prefill-heavy & $8{,}203 \pm 1{,}182$ & $1{,}022 \pm 150$ & 64, 256, 1024\\
  Decode-heavy & $1{,}025 \pm 148$  & $8{,}179 \pm 1{,}194$ & 64, 256, 1024\\
  \bottomrule
\end{tabular}
}
\vspace{-0.5cm}
\end{table}
\subsubsection{Choice of Workloads}
\label{subsec:load-gen}
Each benchmark run draws requests from one of three workloads:
BurstGPT~\cite{wang2025burstgpt}, a real-world production trace, and two
synthetic workloads, prefill-heavy and decode-heavy, based on the summarization
and reasoning scenarios of InferenceMAX~\cite{inference-x}.
Table~\ref{tab:workloads} summarizes their input- and output-length
distributions (per request). We configure the server to ignore end-of-sequence
tokens, so each request generates exactly its sampled output length.

The benchmark tool generates requests in a closed loop~\cite{schroeder2006open},
simulating $C$ concurrent clients, each sending a new request as soon as its
previous one completes. Thus, at most $C$ requests are in flight at a time. We
keep the request rate unbounded so clients do not idle between requests. This
setting matches popular inference use cases such as GRPO~\cite{grpo} rollout
generation and chatbots serving multiple users under gateway API
limits. This is also in line with the InferenceMAX
benchmark~\cite{inference-x}. Each run sends 1,000 requests, and we evaluate
each workload at $C \in \{64, 256, 1024\}$, from a lightly loaded
server to one with every request of the run in flight at once.

\subsubsection{Configuration Space}
We perform strong scaling, keeping the model and workload fixed while increasing
the number of GPUs, starting from the smallest count that fits the model. At
each GPU count, we run every parallelism combination that the following
constraints allow. For the dense model, we vary $G_{tp}$, $G_{pp}$, and
$G_{dp}$. Following standard practice~\cite{vllm-multinode}, we do not use PP
within a node, so $G_{tp} \geq 4$, where $4$ is the number of GPUs per node on
our systems. For the MoE runs, we always enable EP and vary $G_{tp}$ and
$G_{dp}$. We set $G_{pp}{=}1$ because PP splits the model by layers whether the
layers are dense or MoE, so the dense study already covers its behavior.

\subsubsection{Performance Metrics}
\label{subsec:metrics}
We study three key performance metrics for inference: output throughput, time
to first token (TTFT), and time per output token (TPOT). Output throughput
measures the number of output tokens generated per second across all
requests. TTFT is the time from a request's arrival until its first output
token, and TPOT is the average time between consecutive output tokens of a
request. The benchmark tool streams each response and computes all three from
the token arrival times. For TTFT and TPOT, we
report the distribution over all requests of a run, and we repeat each run
three times and report each percentile as the median across the three runs.
To explain these metrics, we also collect two server-side measurements. We
instrument vLLM's scheduler to record the number of running and waiting
requests at every step. We also sample vLLM's metrics endpoint for histograms of
queueing, prefill, and decode time.

\section{Modeling LLM Inference Performance}
\label{sec:model}

In this section, we present an analytical model to understand how workload
characteristics and parallelism degrees affect the performance metrics of
\sref{subsec:metrics}. Rather than predicting absolute performance, the model
captures how and why each metric changes along parallelism degrees, yielding
hypotheses that we test against empirical trends.

\begin{table}[t]
  \centering
  \caption{Performance model inputs.}
  \label{tab:model-notation}
  \small
  \setlength{\tabcolsep}{2pt}
  \begin{tabular}{@{}lp{0.75\columnwidth}@{}}
    \toprule
    Symbol & Description \\
    \midrule
    $C$ & Concurrency---maximum in-flight requests \\
    $S_{in}, S_{out}$ & Input and output tokens per request \\
    \addlinespace[3pt]
    $L$ & Number of transformer layers \\
    $W_{\mathrm{attn}}, W_{\mathrm{ffn}}$ & Parameters per attention/FFN sub-layer \\
    $B_{\mathrm{attn}}, B_{\mathrm{ffn}}$ & Parameter bytes per attention/FFN sub-layer \\
    $n_{\mathrm{kv}}$ & Key-value heads per attention sub-layer \\
    $b_{\mathrm{kv}}$ & KV-cache bytes per token, KV head, and layer \\
    $E, k$ & Experts per FFN sub-layer and experts selected per token ($E{=}k{=}1$ for dense) \\
    \addlinespace[3pt]
    $G_{tp}, G_{pp}, G_{dp}$ & Tensor, pipeline, and data parallelism degrees \\
    $\phi_{\mathrm{ffn}}$ & Fraction of FFN weights per DP group: $1$ (dense) or $1/G_{dp}$ (MoE) \\
    $\mathrm{mbt}$ & Maximum batched tokens per micro-batch \\
    \addlinespace[3pt]
    $B_{\mathrm{hbm}}$ & HBM capacity per GPU (bytes) \\
    $u$ & Fraction of HBM available to the server \\
    $F_{\mathrm{peak}}$ & Peak compute throughput per GPU (FLOP/s) \\
    $\beta_{\mathrm{hbm}}$ & Peak HBM bandwidth per GPU (bytes/s) \\
    \bottomrule
  \end{tabular}
  \vspace{-0.5cm}
\end{table}

\subsection{Setup and Assumptions}
We model an inference server running on $G=G_{tp}G_{pp}G_{dp}$ GPUs at fixed
concurrency $C$ and unbounded request rate, as in our benchmark
(\sref{subsec:load-gen}). All requests have the same input ($S_{in}$) and output
($S_{out}$) lengths. We assume steady-state operation, in which completed
requests are replaced at a constant rate and the distribution across prefill and
decode remains stable, excluding the initial fill and final drain phases. 

The server hosts an $L$-layer LLM with attention and FFN sub-layers of
$W_{\mathrm{attn}}$ and $W_{\mathrm{ffn}}$ parameters ($B_{\mathrm{attn}}$ and
$B_{\mathrm{ffn}}$ bytes), respectively, counting all experts. Each attention sub-layer has
$n_{\mathrm{kv}}$ KV heads, with KV-cache storage of $b_{\mathrm{kv}}$ bytes per
token, head, and layer. Each GPU has a peak compute throughput
$F_{\mathrm{peak}}$, an HBM bandwidth $\beta_{\mathrm{hbm}}$, and
$B_{\mathrm{hbm}}$ bytes of HBM, of which a fraction $u$ is available to the
server.

Assuming balanced routing across DP groups, we first model one group and then
aggregate over $G_{dp}$. For dense models, each group is an independent model
replica on $G_{tp}G_{pp}$ GPUs. For MoE models, the groups replicate the
attention sub-layers while sharding FFN experts across all $G_{tp}G_{dp}$ GPUs
of a stage. We capture this extra sharding with $\phi_{\mathrm{ffn}}$, where
$\phi_{\mathrm{ffn}}{=}1$ for dense models and $\phi_{\mathrm{ffn}}{=}1/G_{dp}$
for MoE models. Table~\ref{tab:model-notation} lists the performance model's
notation.

\subsection{Modeling Demand and KV Capacity}
\label{subsec:capacity}
\emph{Running requests} are those that the scheduler has admitted and that
hold KV-cache memory, in either prefill or decode. Their number per DP group,
$\nres$, is limited by two quantities, the \emph{demand} ($D$) and the
\emph{KV capacity} ($\kvcap$).

The demand is the number of in-flight requests routed to the group, so
$D = C/G_{dp}$ under balanced request routing. The number of running requests
is also limited by the KV-cache memory available to the group. In steady
state, each running request can be anywhere in its decode, so we estimate that
it holds $\bar S = S_{in} + S_{out}/2$ tokens in the KV cache on average.
Dividing the available KV-cache memory by the average KV-cache memory per
request, $\bar B_{\mathrm{kv}}^{\mathrm{req}}$, gives the KV capacity, the number of requests the KV cache can hold:
\vspace{0.9em}
\begin{equation}
  \kvcap = \frac{
    \eqnmarkbox[pssgBlue]{hbm}{uG_{tp}G_{pp}B_{\mathrm{hbm}}}
    - L\bigl(\eqnmarkbox[pssgGreen]{param}{B_{\mathrm{attn}} + \phi_{\mathrm{ffn}}B_{\mathrm{ffn}}}\bigr)
  }{\underbrace{\eqnmarkbox[pssgPurple]{reqkv}{\max(n_{\mathrm{kv}}, G_{tp})\,b_{\mathrm{kv}}\,L\,\bar{S}}}_{\bar B_{\mathrm{kv}}^{\mathrm{req}}}}
  \label{eq:budget}
\annotate[yshift=0.5em, xshift=-0.5em]{above,left,arrow shift=-0.5em}{hbm}{Usable HBM}%
\annotate[yshift=0.5em, xshift=1.75em]{above,left,arrow shift=1.75em}{param}{Parameter memory per layer}%
\begin{tikzpicture}[overlay,remember picture,>=stealth]
  \coordinate (reqelbow) at ([xshift=-4.3em]reqkv.west);
  \node[font=\eqnannotationfont, color=pssgPurple!85, anchor=north,
        align=center, inner sep=1pt] (reqlabel) at ([yshift=-1.1em]reqelbow)
        {Average KV-cache\\memory per request};
  \draw[<-, color=pssgPurple] (reqkv.west) -- (reqelbow)
    -- ([yshift=1.5pt]reqlabel.north);
\end{tikzpicture}%
\end{equation}

We exclude activation memory, so $\kvcap$ is an upper bound. With grouped-query
attention~\cite{ainslie2023gqa}, a model has fewer KV heads than attention
heads. Under TP, each GPU must hold at least one KV head, so KV heads are
replicated when $G_{tp} > n_{\mathrm{kv}}$. The $\max$ in the denominator
accounts for this replication.

The number of running requests per DP group is then
\begin{equation}
  \nres = \min\!\bigl(
    \eqnmarkbox[pssgBlue]{demand}{D},\;
    \eqnmarkbox[pssgGreen]{memory}{\kvcap}
  \bigr)
  \label{eq:capacity}
\annotate[yshift=-0.2em]{below,left}{demand}{Demand}%
\annotate[yshift=-0.2em]{below,right}{memory}{KV capacity}%
\end{equation}
\vspace{0.1em}

When $D \le \kvcap$, the group is \emph{demand-bound}, and every routed request
runs. Otherwise, it is \emph{KV-bound}, and $D - \kvcap$ requests wait in a
queue.

\subsection{Batch Composition}
\label{subsec:batch}
At each step, the scheduler forms a batch with one decode token from every
running request in decode and prompt chunks from requests in prefill
(\sref{sec:bg}). With PP, the batch comprises $G_{pp}$ micro-batches of at most
$\mathrm{mbt}$ tokens each (the token budget). Once a request starts prefill,
its prompt is split into $\lceil S_{in}/\mathrm{mbt}\rceil$ chunks that fill
consecutive micro-batches. Assuming decode tokens use little of the budget,
prefill thus takes about $\lceil S_{in}/(G_{pp}\mathrm{mbt})\rceil$ steps. For outputs of 100 tokens or
more, this is far less than the $S_{out}$ steps of decode, so a request runs for
about $S_{out}$ steps.

By Little's law~\cite{little1961proof}, requests therefore complete and are
replaced at a rate of $\nres/S_{out}$ per step. Each new request spends
$\lceil S_{in}/(G_{pp}\mathrm{mbt})\rceil$ steps in prefill. Assuming
prefills rarely share a step, \emph{mixed} steps make up a
fraction
\begin{equation}
f_{\mathrm{mix}} \approx \min\left(1, \frac{\nres}{S_{out}}
\left\lceil \frac{S_{in}}{G_{pp}\mathrm{mbt}} \right\rceil\right),
\label{eq:fmix}
\end{equation}
with $f_d=1-f_{\mathrm{mix}}$ being the fraction of \emph{decode-only} steps. 

The largest micro-batch at each step sets the pace of the pipeline. In decode,
each running request has its token in one of the $G_{pp}$ micro-batches, so a
decode-only micro-batch holds $n_d \approx \nres/G_{pp}$ tokens. When a new
prompt arrives, only the $n_d$ requests whose tokens just completed the last
stage can be scheduled in the next micro-batch. The number of tokens in the
largest mixed micro-batch, $n_{\mathrm{mix}}$, is therefore
\begin{equation}
n_{\mathrm{mix}} \approx \min(\mathrm{mbt}, n_d + S_{in}) \approx \min\left(\mathrm{mbt}, \nres/G_{pp} + S_{in}\right).
\label{eq:mixed-count}
\end{equation}

\subsection{Execution Time}
\label{subsec:iteration}
We model decode-only micro-batches as memory-bandwidth-bound and mixed
micro-batches as compute-bound~\cite{yuan2024llm}. Each pipeline stage holds
$L/G_{pp}$ layers, sharded across $G_{tp}$ GPUs. For a decode-only
micro-batch, a stage reads its share of the weights from HBM once, together
with the KV caches of the $n_d$ requests. For a mixed micro-batch, each token
costs about two flops per active parameter, and an MoE layer activates $k$ of
its $E$ experts per token. Assuming that communication does not overlap with
computation within a stage, the time a stage takes for a decode-only
($t_d$) or mixed ($t_{\mathrm{mix}}$) micro-batch is
\vspace{1.1em}
\begin{align}
  t_d &\approx
    \eqnmarkbox[pssgBlue]{exec-d-weights}{
      \frac{L(B_{\mathrm{attn}}+\phi_{\mathrm{ffn}}B_{\mathrm{ffn}})}
           {G_{pp}G_{tp}\beta_{\mathrm{hbm}}}}
    +
    \eqnmarkbox[pssgGreen]{exec-d-kv}{
      \frac{n_d\,\bar B_{\mathrm{kv}}^{\mathrm{req}}}
           {G_{pp}G_{tp}\beta_{\mathrm{hbm}}}}
    +
    \eqnmarkbox[pssgPurple]{exec-d-comm}{t^{\mathrm{comm}}(n_d)},
  \label{eq:decode-time}
\annotate[yshift=0.5em]{above,left}{exec-d-weights}{Weight reads}%
\annotate[yshift=0.5em]{above,left}{exec-d-kv}{KV cache reads}%
  \\[0.5em]
  t_{\mathrm{mix}} &\approx
    \eqnmarkbox[pssgVermillion]{exec-mix-compute}{
      \frac{2L(W_{\mathrm{attn}}+\frac{k}{E}W_{\mathrm{ffn}})\,n_{\mathrm{mix}}}
           {G_{pp}G_{tp}F_{\mathrm{peak}}}}
    +
    \eqnmarkbox[pssgPurple]{exec-mix-comm}{t^{\mathrm{comm}}(n_{\mathrm{mix}})}.
  \label{eq:mixed-time}
\annotate[yshift=0.3em]{above,left}{exec-mix-compute}{Compute-bound GEMMs}%
\begin{tikzpicture}[overlay,remember picture,>=stealth]
  \node[anchor=center, color=pssgPurple!85, annotate equations/text,
        inner sep=1pt]
    (exec-comm-label) at ($(exec-d-comm.south)!0.5!(exec-mix-comm.north)$)
    {Communication};
  \draw[->, color=pssgPurple, annotate equations/arrow]
    (exec-comm-label.north) -- (exec-d-comm.south);
  \draw[->, color=pssgPurple, annotate equations/arrow]
    ([xshift=0.9em]exec-comm-label.south -| exec-mix-comm.north)
    -- ([xshift=0.9em]exec-mix-comm.north);
\end{tikzpicture}%
\end{align}
We omit attention flops and activation memory traffic.
We write $t^{\mathrm{comm}}(n)$ for a stage's communication time on a
micro-batch of $n$ tokens, and $t_x^{\mathrm{comp}}$ for the remaining terms of
$t_x$, $x \in \{d,\mathrm{mix}\}$.

Since the stages work on different micro-batches concurrently, the pipeline
completes a batch of $G_{pp}$ micro-batches in about $G_{pp}$ times the stage
time of its largest micro-batch, $G_{pp}t_x$. Under the $\alpha$--$\beta$
model~\cite{thakur2005optimization}, the time of a collective is affine in the
number of tokens $n$ it carries, so the mean communication time over all steps
equals $t^{\mathrm{comm}}$ at the mean micro-batch size
$\bar n=f_dn_d+f_{\mathrm{mix}}n_{\mathrm{mix}}$. The mean batch time is
therefore
\begin{equation}
  \bar T_{\mathrm{batch}}
  \approx
  \underbrace{G_{pp}\bigl(f_dt_d^{\mathrm{comp}}
    + f_{\mathrm{mix}}t_{\mathrm{mix}}^{\mathrm{comp}}\bigr)}
    _{\bar T^{\mathrm{comp}}}
  +
  \underbrace{G_{pp}\,t^{\mathrm{comm}}(\bar n)}
    _{T^{\mathrm{comm}}(\bar n)}.
  \label{eq:mean-batch-time-simplified}
\end{equation}
The factor $G_{pp}$ cancels the $1/G_{pp}$ in each
compute term. PP therefore leaves the weight reads unchanged and affects the KV
reads and GEMM flops only through $n_d$, $n_{\mathrm{mix}}$, and
$f_{\mathrm{mix}}$, since prefill spans fewer steps.

We use SymPy~\cite{meurer2017sympy} and the Z3 solver~\cite{demoura2008z3} to
determine, under the model's assumptions, whether $\bar T^{\mathrm{comp}}$
rises or falls as one parallelism degree increases with the other inputs held
constant. Table~\ref{tab:batch-time-scaling} lists these directions together
with the effect of each degree on $T^{\mathrm{comm}}$.

\begin{table}[h]
  \centering
  \caption{Scaling trends of the mean batch time $\bar T_\mathrm{batch}$ with
  each parallelism degree.}
  \label{tab:batch-time-scaling}
  \setlength{\tabcolsep}{3pt}
  \resizebox{\columnwidth}{!}{
  \begin{tabular}{@{}lccl@{}}
    \toprule
    & \multicolumn{2}{c}{$\bar T^{\mathrm{comp}}$} & \\
    \cmidrule(lr){2-3}
    Degree & Demand-bound & KV-bound & \multicolumn{1}{c}{$T^{\mathrm{comm}}$} \\
    \midrule
    $G_{dp}\boldsymbol{\uparrow}$ (dense) & \makebox[1em][c]{$\boldsymbol{\downarrow}$} & \makebox[1em][c]{$\boldsymbol{\rightarrow}$}
      & \makebox[1.5em][l]{$\boldsymbol{\rightarrow}$}None \\
    $G_{dp}\boldsymbol{\uparrow}$ (MoE) & \makebox[1em][c]{$\boldsymbol{\downarrow}$} & \makebox[1em][c]{\kern0.6em$\boldsymbol{\uparrow}$}
      & \makebox[1.5em][l]{$\boldsymbol{\Uparrow}$}AG + RS per layer \\
    $G_{tp}\boldsymbol{\uparrow}$ & \makebox[1em][c]{$\boldsymbol{\downarrow}$} & \makebox[1em][c]{$\boldsymbol{\updownarrow}$}
      & \makebox[1.5em][l]{$\boldsymbol{\Uparrow}$}Two AR per layer \\
    $G_{pp}\boldsymbol{\uparrow}$ & \makebox[1em][c]{$\boldsymbol{\downarrow}$} & \makebox[1em][c]{\kern0.6em$\boldsymbol{\uparrow}$}
      & \makebox[1.5em][l]{$\boldsymbol{\uparrow}$}Send/recv per stage \\
    \bottomrule
  \end{tabular}
  }
  \par\smallskip
  \parbox{\columnwidth}{\footnotesize $\uparrow$/$\downarrow$:
  increases/decreases, $\rightarrow$: constant, $\updownarrow$: depends on
  inputs, $\Uparrow$: increases in every layer. AR: all-reduce, AG:
  all-gather, RS: reduce-scatter.}
\end{table}

\subsection{From Batch Time to Performance Metrics}
\label{subsec:model-metrics}
We now derive the three metrics of \sref{sec:method} using $\bar T_{\mathrm{batch}}$.

\noindent\textbf{Output Throughput.} Each step generates about one token for 
each of the $\nres$ requests in each of the $G_{dp}$ groups, so
\begin{equation}
  \mathrm{Throughput} \approx \frac{G_{dp}\nres}{\bar T_{\mathrm{batch}}}.
  \label{eq:throughput}
\end{equation}

\noindent\textit{Demand-bound regime.} Here, $G_{dp}\nres=C$, so throughput
increases as $\bar T_{\mathrm{batch}}$ falls. Increasing any degree lowers $\bar
T^{\mathrm{comp}}$ (Table~\ref{tab:batch-time-scaling}). DP for dense models
adds no communication but does not reduce the weight reads in
Eq.~\eqref{eq:decode-time}. Throughput thus grows sublinearly with $G_{dp}$. TP,
PP, and, for MoE models, DP add communication, so throughput can increase or
decrease.

\vspace{0.2em}
\noindent\textit{KV-bound regime.} Here, throughput is $G_{dp}\kvcap/\bar
T_{\mathrm{batch}}$. For dense models, neither $\kvcap$ nor $\bar
T_{\mathrm{batch}}$ depends on $G_{dp}$, so throughput grows linearly with
$G_{dp}$. TP and PP, and DP for MoE models, raise $\kvcap$ by sharding the
weights, but they also add communication, and the larger batch can raise $\bar
T^{\mathrm{comp}}$. Thus, throughput can rise or fall with these degrees.

\begin{hypothesis}{1}{Output Throughput Scaling}
  \begin{hypitems}
    \item \textbf{DP-Dense:} Throughput grows sublinearly with $G_{dp}$ when
    demand-bound and linearly when KV-bound.

    \item \textbf{TP, PP, DP-MoE:} Throughput improves only while the drop in
    batch time (demand-bound) or the gain in KV capacity (KV-bound) outweighs
    the added communication, so it can rise or fall. TP and DP-MoE add
    communication in every layer, but PP does not.
  \end{hypitems}
\end{hypothesis}

\vspace{0.2em}
\noindent\textbf{TTFT.} We decompose TTFT into queueing time $T_{\mathrm{q}}$
and prefill latency $T_{\mathrm{pf}}$, so
$\mathrm{TTFT} \approx T_{\mathrm{q}} + T_{\mathrm{pf}}$.

Once scheduled, a request's $\lceil S_{in}/\mathrm{mbt}\rceil$ prompt chunks
(\sref{subsec:batch}) traverse the $G_{pp}$ pipeline stages in consecutive
micro-batches. Each micro-batch takes $t_{\mathrm{mix}}$ (Eq.~\eqref{eq:mixed-time}) per stage.
The prefill latency is then given by a standard pipeline formula:
\begin{equation}
  T_{\mathrm{pf}} \approx
  \bigl(G_{pp}{-}1 + \lceil S_{in}/\mathrm{mbt}\rceil\bigr)t_{\mathrm{mix}}.
  \label{eq:prefill-time}
\end{equation}

Queueing has two sources. First, a KV-bound group runs only $\kvcap$ of its $D$
requests, leaving $\nwait=\max(D-\kvcap,0)$ waiting to be admitted. Each of the
$\nres$ running requests takes $T_{\mathrm{pf}}+(S_{out}-1)\bar
T_{\mathrm{batch}}$ to complete. By Little's law~\cite{little1961proof}, the
average queueing delay is therefore $\nwait/\nres$ times the lifetime of a
running request. Second, admitted requests may queue when multiple requests
arrive together and each batch's token budget ($G_{pp}\mathrm{mbt}$) is not
enough to process them at the same time. Let $\nburst$ be the average number of
other requests arriving together with a given request, ranging from $\nburst\approx0$ for slow arrivals to
$\nburst\approx\nres$ for a burst. A request then waits behind roughly
$\nburst/2$ prefills. Thus,
\vspace{0.8em}
\begin{equation}
  T_{\mathrm{q}} \approx
  \eqnmarkbox[pssgBlue]{q-slot}{\frac{\nwait}{\nres}
    \left[T_{\mathrm{pf}}+(S_{out}-1)\bar T_{\mathrm{batch}}\right]}
  +
  \eqnmarkbox[pssgGreen]{q-prefill}{\frac{\nburst}{2}\,
    \lceil S_{in}/\mathrm{mbt}\rceil\,t_{\mathrm{mix}}}.
  \label{eq:queue-time}
\annotate[yshift=0.3em]{above,right}{q-slot}{KV-slot wait}%
\annotate[yshift=0.3em, xshift=-0.5em]{above,right,arrow shift=-0.5em}{q-prefill}{Prefill wait}%
\end{equation}

\noindent\textit{Demand-bound regime.} When $D \le \kvcap$, $\nwait = 0$, and
adding the prefill wait to Eq.~\eqref{eq:prefill-time} and factoring out $G_{pp}t_{\mathrm{mix}}$ gives
\begin{equation}
  \mathrm{TTFT} \approx
  \Bigl(1 + \frac{(1+\nburst/2)\,\lceil S_{in}/\mathrm{mbt}\rceil - 1}{G_{pp}}\Bigr)\,
  G_{pp}t_{\mathrm{mix}}.
  \label{eq:ttft-demand}
\end{equation}
Increasing $G_{pp}$ shrinks the factor in parentheses, while
$G_{pp}t_{\mathrm{mix}}$ changes only through $n_{\mathrm{mix}}$ and
communication. Since $n_{\mathrm{mix}}$ does not grow with $G_{pp}$
(Eq.~\eqref{eq:mixed-count}) and PP communication is point-to-point rather than
per layer, TTFT is likely to fall with PP until communication dominates. DP
lowers the demand per group, $D=C/G_{dp}$. This bounds $\nburst \le \nres = D$
and, when $n_{\mathrm{mix}} < \mathrm{mbt}$, shrinks $n_{\mathrm{mix}}$
(Eq.~\eqref{eq:mixed-count}). DP for dense models adds no communication, so
TTFT falls with $G_{dp}$. TP shards the GEMMs and thus shortens
$t_{\mathrm{mix}}$, and DP for MoE models lowers $D$ as for dense models. Both,
however, add communication in every layer, so TTFT may increase or decrease.

\noindent\textit{KV-bound regime.} When $D>\kvcap$, $\nres=\kvcap$ and
$\nwait/\nres = (D/\kvcap - 1) > 0$. With outputs of hundreds of tokens, the slot
wait dominates in Eq.~\eqref{eq:queue-time}, so
\begin{equation}
  \mathrm{TTFT} \approx (D/\kvcap-1)(S_{out}-1)\bar T_{\mathrm{batch}}.
  \label{eq:ttft-kv}
\end{equation}
Every degree shortens this queue until the group becomes demand-bound, as long
as $\bar T_{\mathrm{batch}}$ does not grow faster. DP lowers $D$, and TP, PP, and DP (for MoE) raise $\kvcap$.
\begin{hypothesis}{2}{TTFT Scaling}
  \begin{hypitems}
    \item \textbf{Demand-bound:} PP lowers TTFT until communication
    dominates. DP-Dense lowers TTFT by reducing the demand per group. TP and
    DP-MoE shorten prefill or reduce demand but add communication in every
    layer, so they may help or hurt.
    \item \textbf{KV-bound:} Queueing dominates TTFT. Increasing any degree
    reduces TTFT until the group is demand-bound, if the queue shrinks
    faster than the batch time grows.
  \end{hypitems}
\end{hypothesis}

\noindent\textbf{TPOT.} A running request generates one new token per batch, 
so $\mathrm{TPOT} \approx \bar T_{\mathrm{batch}}$, and
Table~\ref{tab:batch-time-scaling} gives its scaling directly.

\begin{hypothesis}{3}{TPOT Scaling}
  \begin{hypitems}
    \item \textbf{DP-Dense:} TPOT decreases with $G_{dp}$ when demand-bound and
    stays flat when KV-bound.

    \item \textbf{TP, PP, DP-MoE:} These add communication but shorten compute
    when demand-bound, so TPOT can fall. When KV-bound, the larger $\kvcap$ also
    enlarges the batch, so TPOT is more likely to rise.
  \end{hypitems}
\end{hypothesis}

\section{Experimental Setup}
\label{sec:setup}
\begin{figure*}[h]
  \centering
  \includegraphics[width=\textwidth]{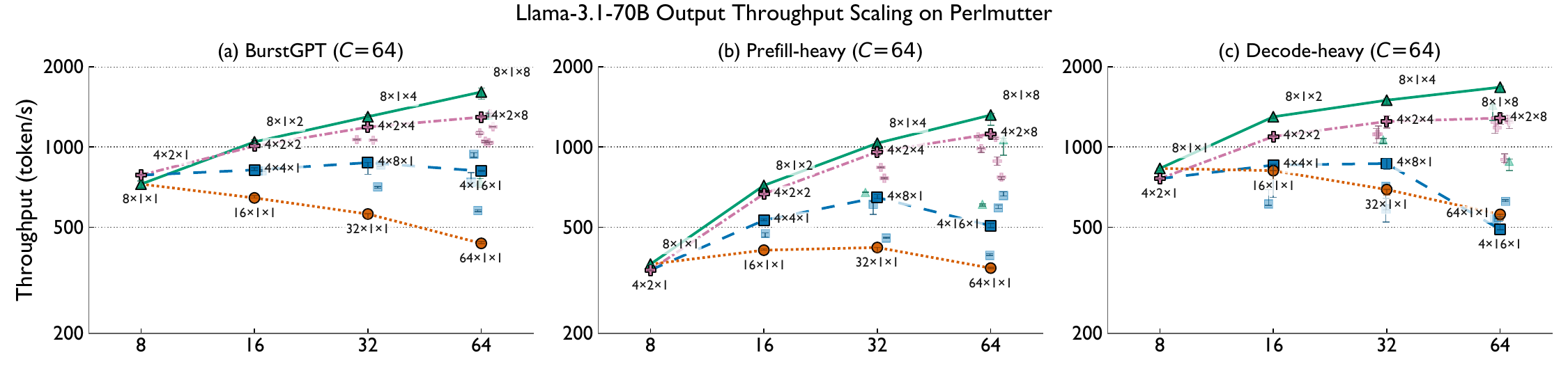}\\
  \includegraphics[width=\textwidth]{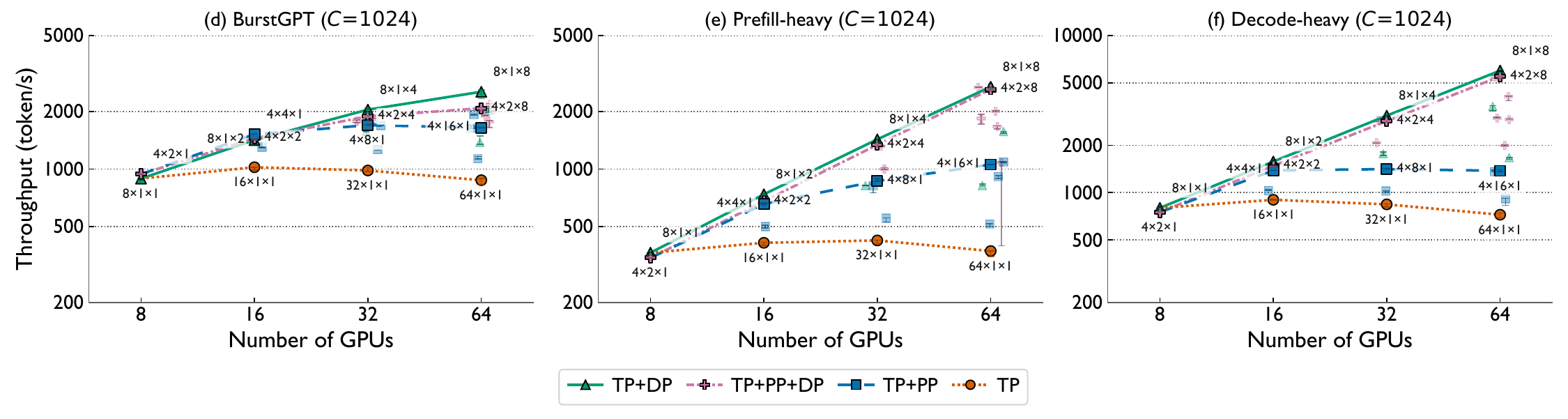}
  \caption{Output throughput scaling for the dense model across workloads and
concurrencies ($C$). Points denote parallel configurations. Lines trace
scaling paths, with one parallelism changing at a time. Points on the
lines are labeled $G_{tp}{\times}G_{pp}{\times}G_{dp}$.}
  \label{fig:dense-tput-paths}
  \vspace{-0.5cm}
\end{figure*}

In this section, we describe the systems and software stack used in our
experiments and the vLLM tuning parameters.

\paragraph{Systems}
We use the Perlmutter~\cite{perlmutter} and Alps~\cite{alps} systems. Each
Perlmutter node has four 40~GB NVIDIA A100 GPUs, and each Alps node has four
96~GB NVIDIA GH200 GPUs. Both use NVLink within a node and HPE
Slingshot~11~\cite{slingshot} across nodes. Due to GPU allocation constraints,
we run Llama-3.1-70B on Perlmutter and GPT-OSS-120B on Alps. Llama-3.1-70B
requires at least eight 40~GB GPUs and GPT-OSS-120B at least four 96~GB GPUs, so
we scale from eight to 64 GPUs on Perlmutter and from four to 32 on Alps.

\paragraph{Software Stack}
Both machines use CUDA~12.9, NCCL~2.27.5, Libfabric~1.22, and vLLM~0.15.1.
Perlmutter uses PyTorch~2.9.1 and aws-ofi-nccl~v1.6.0~\cite{aws-ofi-nccl}
plugin, while Alps uses PyTorch~2.10 and aws-ofi-nccl~v1.17.2. We profile
selected runs with Nsight Systems~\cite{nsys}. 

\paragraph{Performance Tuning}
We set vLLM's \texttt{max\_num\_seqs}=1024 so it does not cap the largest
concurrency. Because vLLM sizes the KV-cache pool without accounting for
CUDA-graph memory, we set \texttt{gpu\_memory\_utilization} ($u$) to 0.85 rather
than the default 0.90 to avoid out-of-memory errors. We sweep
\texttt{max\_num\_batched\_tokens} (mbt) over $\{2048,4096,8192,16384\}$ and
report each metric at its best setting. For MoE, we use vLLM's
\texttt{allgather\_reducescatter} dispatcher because all-to-all backends such as
DeepEP~\cite{deepep2025} require InfiniBand or RoCE with GPUDirect Async across
nodes, which Slingshot lacks. We use the same dispatcher within and across nodes.

\section{Dense Model Inference}
\label{sec:dense}
In this section, we present the results of benchmarking Llama-3.1-70B inference
on Perlmutter.

\subsection{Output Throughput Scaling}
\begin{figure}[h]
  \centering
  \includegraphics[height=1.80in]{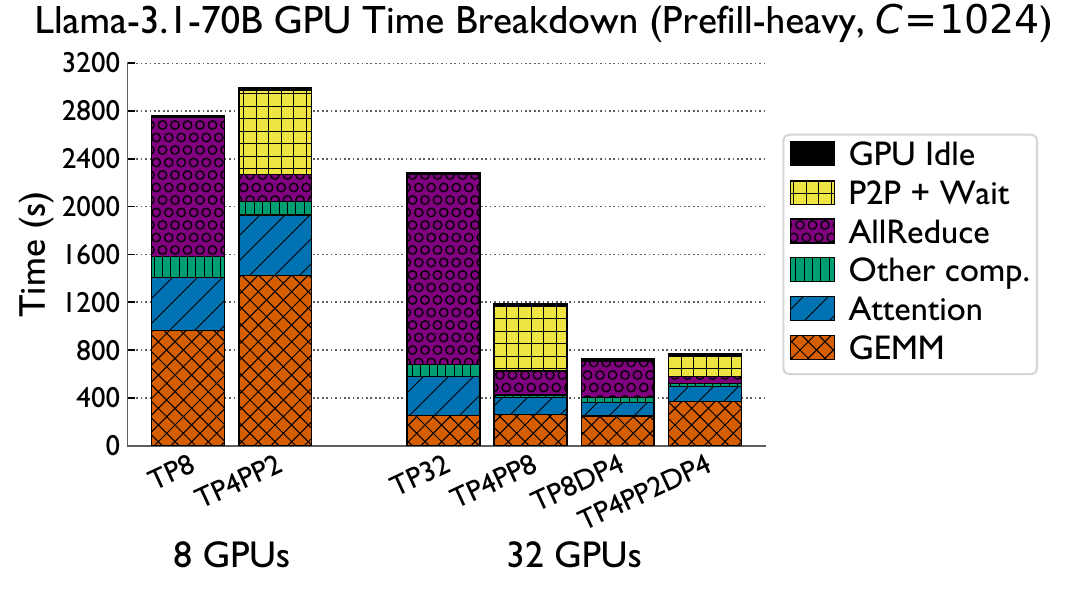}
  \caption{GPU-time breakdown, averaged over all ranks of a configuration, for
  the prefill-heavy workload.} 
  \label{fig:dense-breakdown}
  \vspace{-0.2cm}
\end{figure}

\begin{figure}[h]
  \centering
  \includegraphics[width=\columnwidth]{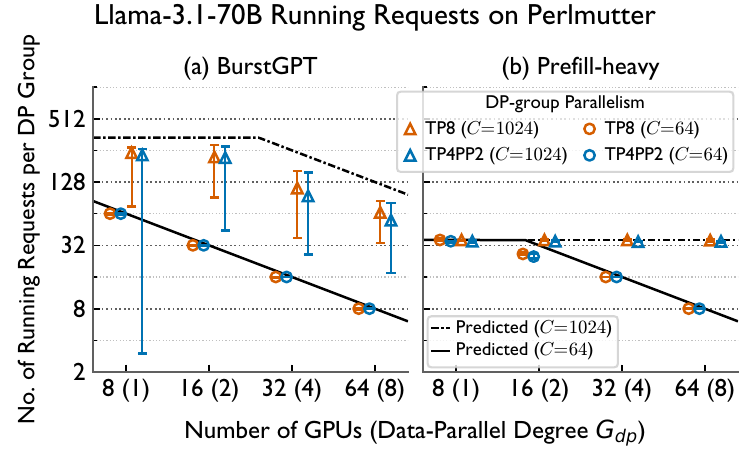}
  \caption{Running requests per DP group ($\nres$). Markers denote the empirical
  median with IQR whiskers. The lines plot the prediction of
  Eq.~\eqref{eq:capacity}. A constant $\nres$ indicates KV-bound groups, and
  a decreasing one demand-bound groups.}
  \label{fig:dense-active}
  \vspace{-0.5cm}
\end{figure}
\begin{figure*}[h]
  \centering
  \includegraphics[height=1.80in]{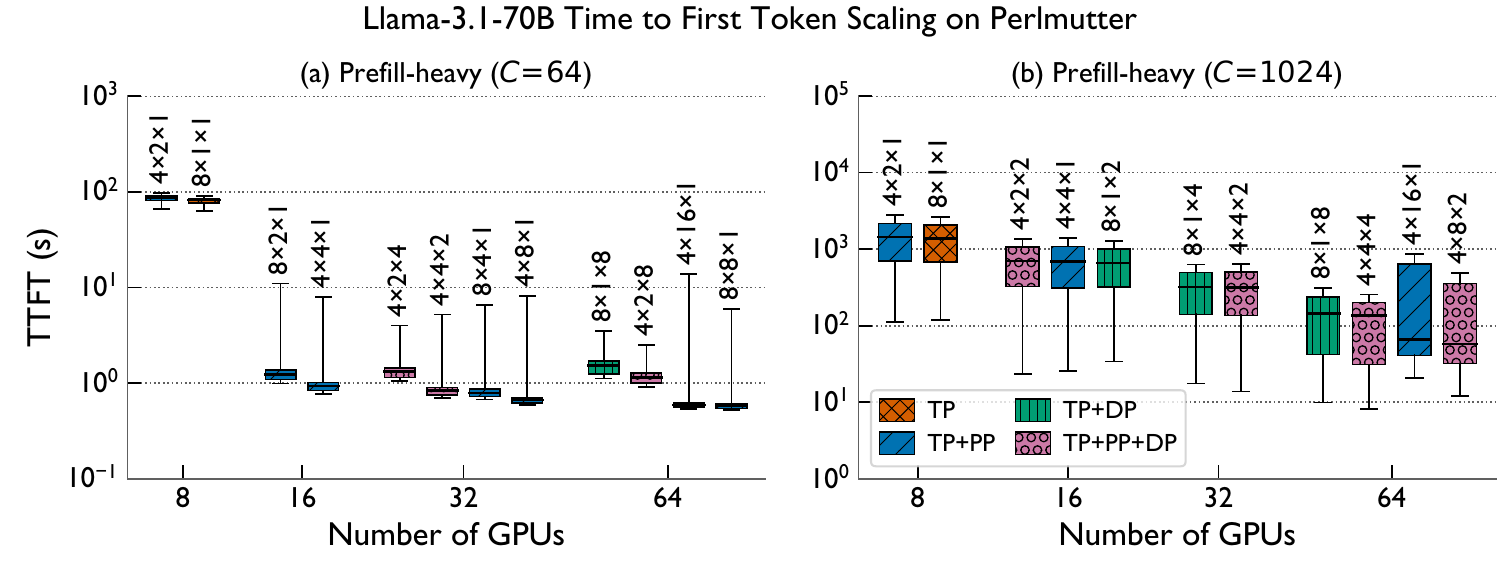}%
  \includegraphics[height=1.80in]{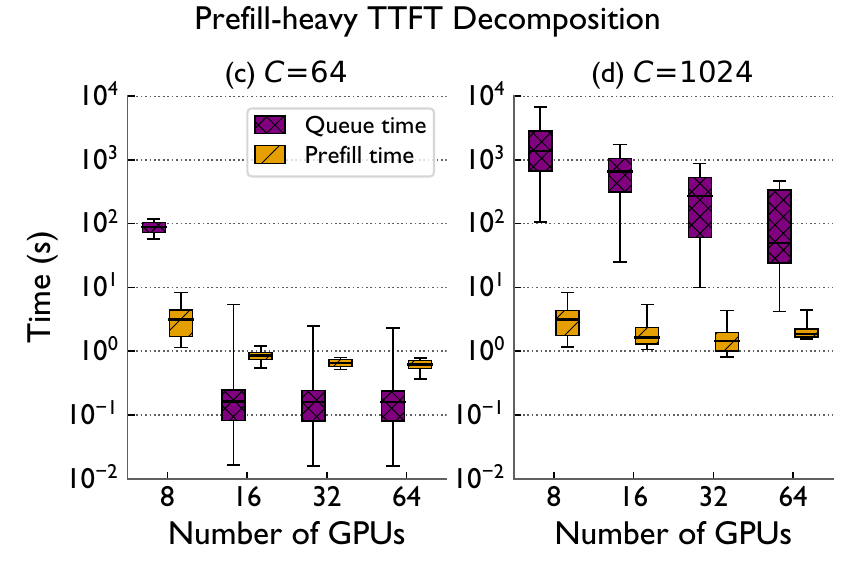}
  \caption{(a,b) TTFT. At each GPU count, we plot the union of the two
  best configurations by median and by P95 TTFT, labeled
  $G_{tp}{\times}G_{pp}{\times}G_{dp}$. (c,d) Its split into queue and
  prefill time for the lowest-median configuration.
  }
  \vspace{-0.3cm}
  \label{fig:dense-ttft}
\end{figure*}

Fig.~\ref{fig:dense-tput-paths} compares the output throughput scaling 
across workloads and concurrencies. The color and shape of each point
denote the active parallelism degrees. Four scaling paths start from the
configurations at eight GPUs, increasing one degree at a time: \pTP{} from TP8
to TP64, \pTPPP{} from TP4PP2 to TP4PP16, and two DP paths, \pTPDP{} from TP8 to
TP8DP8 and \pTPPPDP{} from TP4PP2 to TP4PP2DP8. The translucent points represent
all other configurations run.

For prefill-heavy at $C{=}1024$ (Fig.~\ref{fig:dense-tput-paths}e), the
two DP paths (\pTPDP{} and \pTPPPDP{}) achieve higher throughput and scaling
efficiency than the \pTP{} and \pTPPP{} paths beyond eight GPUs. This trend
holds across workloads and concurrencies. The GPU-time breakdown in
Fig.~\ref{fig:dense-breakdown} explains why. At 32 GPUs, TP32 spends over 70\%
of its time in all-reduce communication. TP4PP8 is faster because its
all-reduce remains within a node, but it incurs substantial P2P + Wait time,
which combines inter-stage transfers and pipeline bubbles. Bubbles can 
arise due to unequal micro-batch durations, for instance when a longer mixed
micro-batch precedes a decode-only one. DP adds no inter-group communication and
therefore performs best. This is consistent with H1(b). TP and PP improve
throughput only while their compute gains outweigh the added communication,
with TP communicating more than PP.

The scaling efficiency of \pTPDP{} and \pTPPPDP{} depends on workload and
concurrency. For prefill-heavy (Fig.~\ref{fig:dense-tput-paths}b,e), the
efficiency of \pTPDP{} improves from 45\% at $C{=}64$ to 93\% at $C{=}1024$.
Decode-heavy shows the same trend (Fig.~\ref{fig:dense-tput-paths}c,f), while
BurstGPT remains sublinear (Fig.~\ref{fig:dense-tput-paths}a,d) at both
concurrencies. As H1(a) predicts, scaling efficiency depends on whether each DP
group is demand- or KV-bound. Fig.~\ref{fig:dense-active}a,b plots the sampled
running requests per DP group ($\nres$) against Eq.~\eqref{eq:capacity}. As
$G_{dp}$ increases, $\kvcap$ stays fixed while $D=C/G_{dp}$ falls, so a decreasing
$\nres$ indicates demand-bound groups and a constant $\nres$ KV-bound groups.
Prefill-heavy (Fig.~\ref{fig:dense-active}b) becomes demand-bound at
$C{=}64$ but remains KV-bound at $C{=}1024$, explaining its sublinear and
near-linear scaling in the respective cases. BurstGPT becomes demand-bound
beyond 16 GPUs even at $C{=}1024$, so its scaling remains sublinear. 

\begin{observation}[(Dense)]{obs:d1}
  Once a model fits in memory, DP achieves the highest output throughput
  because it adds no communication, while TP is limited by
  all-reduce and PP by pipeline bubbles. DP scales nearly linearly when 
  KV-bound and sublinearly when demand-bound.
\end{observation}

The model-parallel configuration within each DP group also affects throughput
scaling. For prefill-heavy at $C{=}64$ (Fig.~\ref{fig:dense-tput-paths}b),
\pTPDP{} scales better than \pTPPPDP{} and is 18\% faster at 64 GPUs. At
$C{=}1024$ (Fig.~\ref{fig:dense-tput-paths}e), the gap narrows to 3\%.
Decode-heavy follows the same trend (Fig.~\ref{fig:dense-tput-paths}c,f).
Fig.~\ref{fig:dense-active}b explains this. At $C{=}64$, $\nres$ falls from 36
to $\sim$8 with GPU count, while at $C{=}1024$ it remains near 36. In
Fig.~\ref{fig:dense-breakdown}, at eight GPUs, TP4PP2 already spends
1.5$\times$ longer in GEMMs than TP8 because PP does not shard weight reads
across GPUs as TP does (\sref{subsec:iteration}). Since this weight-read cost is
independent of $\nres$, its relative cost increases as $\nres$
falls, and \pTPPPDP{} falls behind \pTPDP{} at low concurrency.

\begin{observation}[(Dense)]{obs:d2}
Within each DP group, the model-parallel configuration matters. Configurations
that perform similarly at small scale can diverge as DP scales, because fewer
requests run per group and PP's fixed weight-read cost becomes more significant.
\end{observation}

\begin{figure}[t]
  \centering
  \includegraphics[width=\columnwidth]{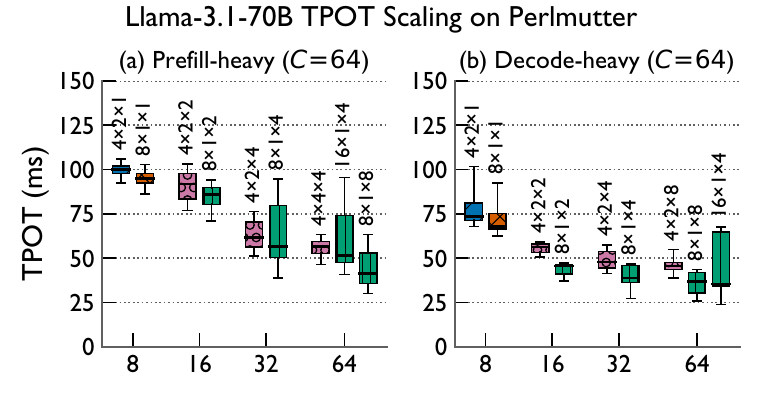}
  \includegraphics[width=\columnwidth]{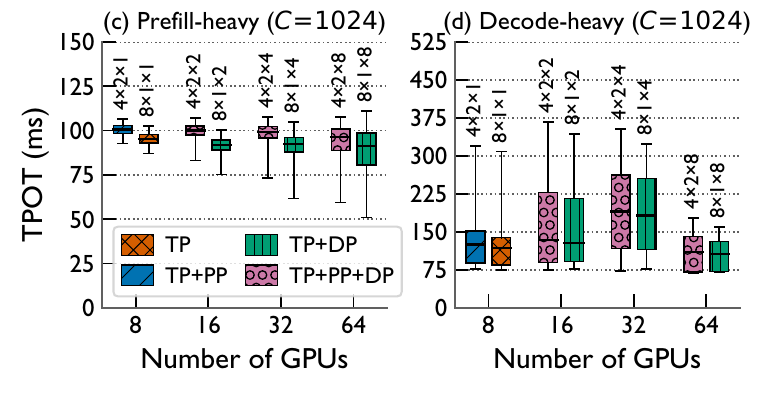}
  \caption{TPOT scaling across workloads. At each GPU count, we plot the union
  of the two best configurations by median and by P95 TPOT, labeled
  $G_{tp}{\times}G_{pp}{\times}G_{dp}$.}
  \label{fig:dense-tpot}
  \vspace{-0.5cm}
\end{figure}

\begin{figure*}[h]
  \centering
  \includegraphics[width=\textwidth]{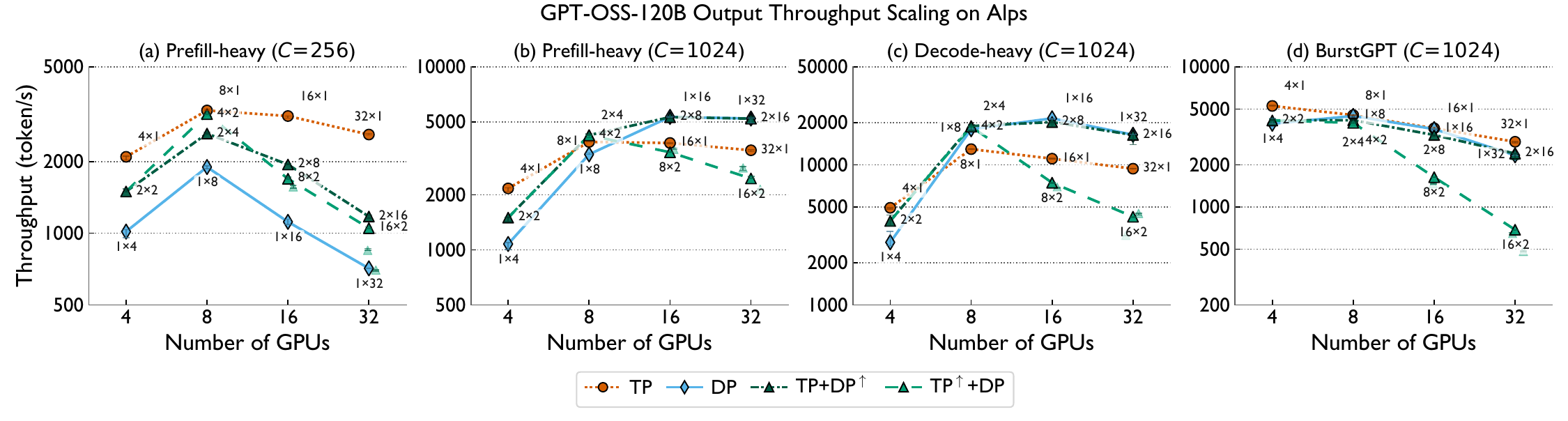}
  \caption{Output throughput scaling for the MoE model with expert parallelism.
  Points denote parallel configurations. Lines trace four scaling paths, with
  one parallelism degree changing at a time. Points on the lines are labeled
  $G_{tp}{\times}G_{dp}$ and $G_{ep}{=}G_{tp}G_{dp}$.}
  \label{fig:moe-tput-paths}
\end{figure*}

\subsection{TTFT and TPOT Scaling}
We next examine TTFT trends for the prefill-heavy workload in
Fig.~\ref{fig:dense-ttft}a,b. At each GPU count, we plot the union of the two
best configurations by median and by P95 TTFT. At $C{=}64$
(Fig.~\ref{fig:dense-ttft}a), the lowest median TTFT drops from 81~s at eight
GPUs to under one second at 16 GPUs. At $C{=}1024$ (Fig.~\ref{fig:dense-ttft}b),
it starts much higher, at 1,377~s, and decreases only gradually to 57~s at 64
GPUs. 

Queueing explains the trends at both concurrencies, as H2(b) predicts. We
decompose TTFT into queue and prefill time for the configuration with the lowest
median TTFT in Fig.~\ref{fig:dense-ttft}c,d. These distributions come from 
vLLM's server-side histograms, which need not sum exactly to the client-measured
median TTFT but are close. At eight GPUs, both concurrency settings 
are KV-bound (Fig.~\ref{fig:dense-active}b), and queueing accounts for nearly
all of TTFT. At $C{=}64$, adding GPUs makes the groups demand-bound and the 
queue time becomes negligible. At $C{=}1024$, the groups remain KV-bound
through 64 GPUs, so queue time falls only as the total KV capacity grows. Once
queueing is negligible at $C{=}64$, the lowest median TTFT configurations use
high PP, consistent with H2(a), because PP pipelines prompt chunks across
stages and shortens prefill. 

P95 TTFT favors different configurations. At $C{=}64$
(Fig.~\ref{fig:dense-ttft}a), the lowest-P95 configuration shifts from high PP
at 16 GPUs (TP4PP4) to high DP at 32 and 64 GPUs
(TP4PP2DP4, TP4PP2DP8), despite having a higher median TTFT than high PP. The
same trend holds at $C{=}1024$. The tail comes from requests that arrive
together and wait behind one another's prefills ($\nburst$ in
Eq.~\eqref{eq:queue-time}). DP splits these arrivals across groups, bounding
$\nburst$ by $D=C/G_{dp}$ and reducing the wait.

\begin{observation}[(Dense)]{obs:d3}
  For dense models, queueing dominates TTFT while DP groups are KV-bound and
  falls as GPUs are added. Once demand-bound, configurations with high PP
  generally achieve lower median TTFT, and high DP achieves lower P95 TTFT.
\end{observation}

We next examine TPOT (Fig.~\ref{fig:dense-tpot}). H3(a) predicts that TPOT
decreases with GPU count when DP groups are demand-bound and remains flat when
they are KV-bound. Beyond eight GPUs (Fig.~\ref{fig:dense-tpot}a--d), high DP
configurations achieve the lowest median and P95 TPOT. At $C{=}64$
(Fig.~\ref{fig:dense-tpot}a,b), median TPOT decreases with scale for both
workloads, roughly halving by 64 GPUs for prefill-heavy. Here, the groups become
demand-bound (Fig.~\ref{fig:dense-active}b), so each step processes fewer
requests and becomes faster. At $C{=}1024$ (Fig.~\ref{fig:dense-tpot}c,d), the
groups remain KV-bound and prefill-heavy TPOT stays flat. Decode-heavy TPOT instead
worsens at intermediate scales. This deviates from H3(a), because vLLM over-admits requests based on their
short prompts, but as their KV caches grow during decode, it preempts some and
later readmits them. This wait contributes to TPOT rather than TTFT. Our
performance model misses this because it uses the mean sequence length $\bar S$
and does not model preemption.

\begin{observation}[(Dense)]{obs:d4}
  TPOT decreases with GPU count when DP groups are demand-bound
  and stays flat when they are KV-bound. For decode-heavy workloads, however,
  vLLM over-admission and preemption can increase TPOT.
  \end{observation}

\section{Mixture-of-Experts Model Inference}
\label{sec:moe}
In this section, we present the results of benchmarking GPT-OSS-120B inference
on Alps. 

\subsection{Output Throughput Scaling}
\label{subsec:moe-tput}
Fig.~\ref{fig:moe-tput-paths} presents the output throughput scaling for
GPT-OSS-120B on Alps. Four scaling paths start from the configurations at four
GPUs, increasing one degree at a time: \pTP{} from TP4 to TP32, \pDP{} from DP4
to DP32, and two mixed paths, \pTPDPup{} from TP2DP2 to TP2DP16 and \pTPupDP{}
from TP2DP2 to TP16DP2, where the arrows mark the degree that grows. All runs use EP with $G_{ep}{=}G_{tp}G_{dp}$.

\begin{figure}[t]
  \centering
  \includegraphics[width=\columnwidth]{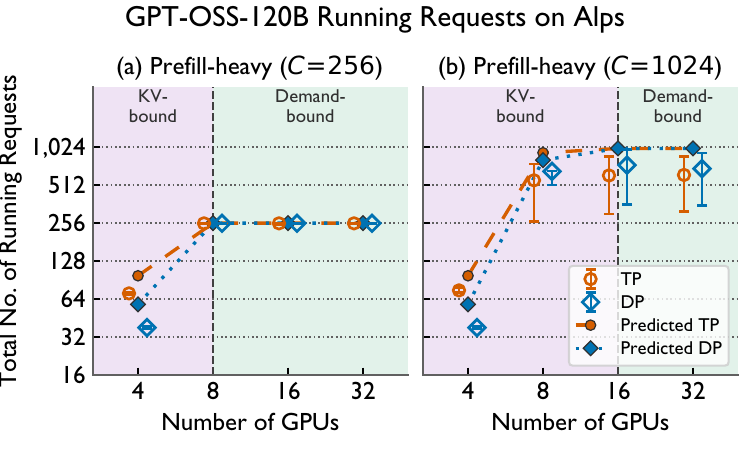}
  \caption{Total running requests ($\nres G_{dp}$) vs.\ GPU count.
  Markers denote the median, bars the interquartile range, and lines the model
  (Eq.~\eqref{eq:capacity}). The total rises while KV-bound and flattens once
  demand-bound.}
  \label{fig:moe-capacity}
  \vspace{-0.5cm}
\end{figure}

For prefill-heavy at $C{=}256$ (Fig.~\ref{fig:moe-tput-paths}a),
throughput increases from four to eight GPUs and then decreases along every
path. At $C{=}1024$ (Fig.~\ref{fig:moe-tput-paths}b), throughput along the DP
paths (DP and \pTPDPup{}) increases up to 16 GPUs and then decreases. Decode-heavy at
$C{=}1024$ (Fig.~\ref{fig:moe-tput-paths}c) follows a similar trend, while for
BurstGPT (Fig.~\ref{fig:moe-tput-paths}d), throughput decreases with GPU count.
As H1(b) predicts, throughput stops scaling once the groups are demand-bound.
Fig.~\ref{fig:moe-capacity}a,b plots the total running requests, $\nres G_{dp}$,
for prefill-heavy along the TP and DP paths. At four GPUs, both paths are
KV-bound, with $\nres G_{dp}\ll C$. The groups become demand-bound at eight GPUs
for $C{=}256$ and at 16 GPUs for $C{=}1024$. Beyond that point, more GPUs only
add communication. BurstGPT's short sequences keep its groups demand-bound at
every scale.

\begin{figure}[t]
  \centering
  \includegraphics[height=1.80in]{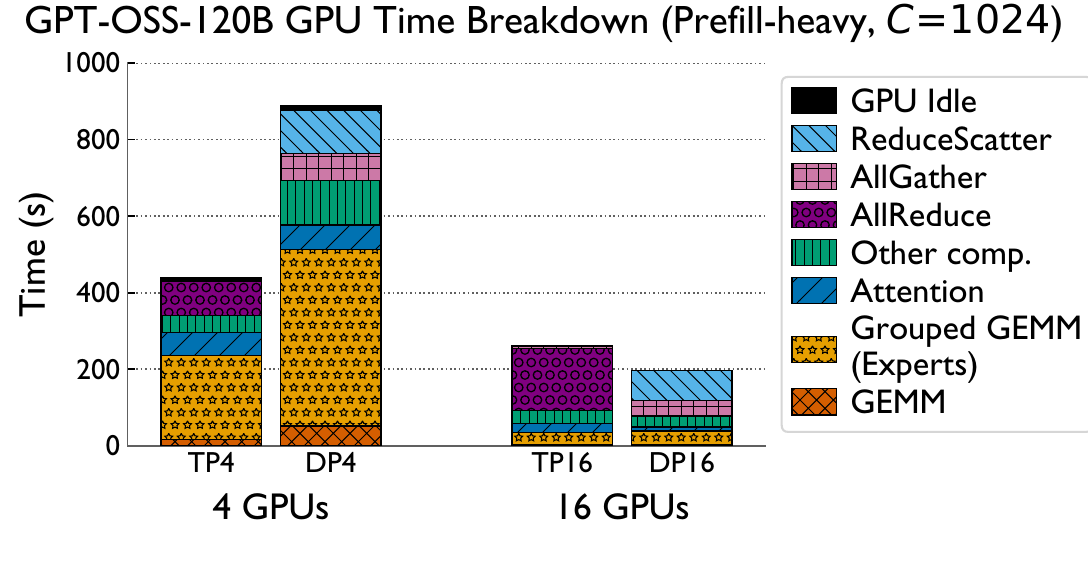}
  \caption{GPU-time breakdown by component, averaged over all ranks. At four
  GPUs, DP spends substantially more time in the expert grouped GEMMs than TP.}
  \label{fig:moe-profile-breakdowns}
  \vspace{-0.8cm}
\end{figure}

\begin{observation}[(MoE)]{obs:m1}
  Adding GPUs improves throughput only when KV-bound. Once demand-bound,
  additional GPUs add communication without increasing throughput.
\end{observation}

At four GPUs, TP4 achieves the highest throughput in every panel
(Fig.~\ref{fig:moe-tput-paths}a--d). For prefill-heavy at $C{=}1024$, however,
DP and \pTPDPup{} outperform TP beyond eight GPUs despite starting slower.
Decode-heavy follows the same trend (Fig.~\ref{fig:moe-tput-paths}c).
Fig.~\ref{fig:moe-profile-breakdowns} explains why. At four GPUs, DP4 spends
$2.1\times$ more time in MoE grouped GEMMs than TP4. This is because vLLM pads
each DP group's token batch to the largest across groups for CUDA graph
compatibility. Since the groups are KV-bound, queued requests enter throughout
the run, spreading prefills over time. A mixed batch in one group leads to
padding overhead for others. At 16 GPUs, the groups are demand-bound and all
1,000 requests start prefill early. The fill phase of the run has mostly mixed
batches, and the later phase has decode-only batches. Therefore,
DP16's GEMMs are only $1.1\times$ slower than TP16's. Communication then
dominates, and TP16's all-reduces cost more than DP16's all-gathers and
reduce-scatters, so DP16 is faster.

At $C{=}256$ (Fig.~\ref{fig:moe-tput-paths}a), TP achieves the highest
throughput at every scale. Because concurrency is less than the 1,000 
requests a run sends, completed requests are replaced throughout the run, so
prefills remain spread out even once the groups are demand-bound. From the
scheduler logs of the DP runs, we measure that processing 90\% of the prefill
tokens takes 85\% of the run at every GPU count for this concurrency, against
about half the run at $C{=}1024$ beyond eight GPUs.

\begin{observation}[(MoE)]{obs:m2}
  DP padding is costly when prefills arrive throughout the run,
  as when KV-bound or when new requests keep replacing completed
  ones. When all requests run at once, padding is small, and DP scales best
  because it communicates less than TP.
\end{observation}

\subsection{TTFT and TPOT Scaling}
\begin{figure}[h]
  \centering
  \includegraphics[width=\columnwidth]{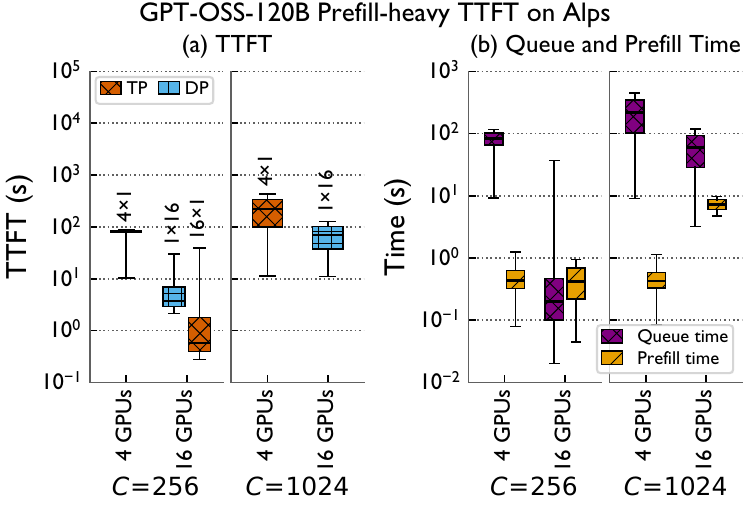}
  \caption{(a) TTFT. At each GPU count, we plot the union of the best
  configurations by median and by P95 TTFT, labeled $G_{tp}{\times}G_{dp}$.
  (b) Its split into queue and prefill time for the lowest-median
  configuration.}
  \label{fig:moe-ttft}
\end{figure}

Fig.~\ref{fig:moe-ttft}a reports TTFT for prefill-heavy at four and 16 GPUs,
plotting the union of the best configurations by median and P95 TTFT. At
$C{=}256$, the lowest median TTFT falls from 81~s to 0.58~s as the groups become
demand-bound (Fig.~\ref{fig:moe-capacity}a). Nearly all of this drop comes from
queue time (Fig.~\ref{fig:moe-ttft}b), as H2(b) predicts for KV-bound groups. At
$C{=}1024$, TTFT falls only from 220~s to 70~s. Although the groups are
demand-bound at 16 GPUs (Fig.~\ref{fig:moe-capacity}b), queueing persists
because of the prefill wait in Eq.~\eqref{eq:queue-time}. All 1,000 requests
arrive together, so each group admits a burst with $\nburst \approx \nres$.
Prefill time also increases, increasing from 0.4~s to 7.3~s
(Fig.~\ref{fig:moe-ttft}b).

The best parallelism strategy for median TTFT changes with concurrency in
Fig.~\ref{fig:moe-ttft}a. At $C{=}256$, TP achieves the lowest median TTFT at 16
GPUs, while DP has the lowest median TTFT at $C{=}1024$ and 16 GPUs. At
$C{=}256$, DP ($1{\times}16$) still achieves the lowest P95 TTFT, consistent
with the dense model case: DP spreads simultaneous arrivals across groups,
allowing more requests to begin prefill earlier.

\begin{observation}[(MoE)]{obs:m3}
  Similar to dense models, TTFT drops when going from KV-bound to demand-bound because
  queueing falls. At high concurrency, prefill wait can keep TTFT high even
  without KV-capacity queueing. TP minimizes median
  TTFT at low concurrency. DP achieves lower P95 TTFT.  
\end{observation}

\begin{figure}[h]
  \centering
  \includegraphics[width=\columnwidth]{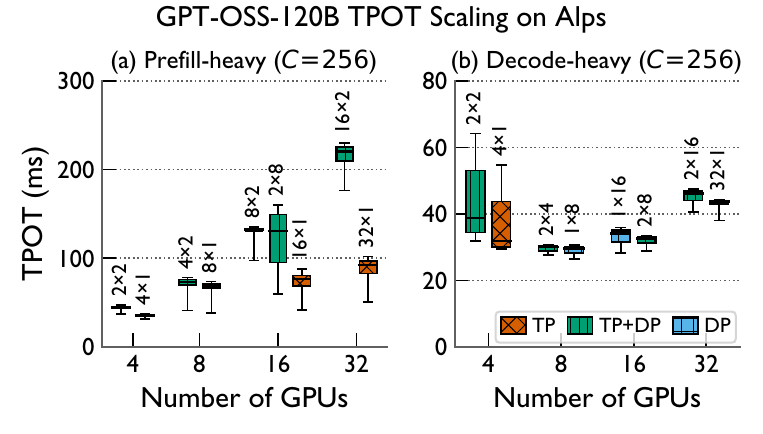}
  \caption{TPOT scaling across workloads. At each GPU count, we plot the union
  of the two best configurations by median and by P95 TPOT, labeled
  $G_{tp}{\times}G_{dp}$.}
  \label{fig:moe-tpot}
  \vspace{-0.5cm}
\end{figure}

Fig.~\ref{fig:moe-tpot} presents TPOT for prefill-heavy and decode-heavy at
$C{=}256$, plotting the union of the two best configurations by median and by
P95 TPOT. For prefill-heavy (Fig.~\ref{fig:moe-tpot}a), TPOT nearly doubles from
four to eight GPUs. At eight GPUs, the groups become demand-bound
(Fig.~\ref{fig:moe-capacity}a), increasing both $\nres$ and the fraction of
mixed batches, $f_{\mathrm{mix}}$ (Eq.~\eqref{eq:fmix}), which delay
decodes~\cite{DistServe}. Beyond eight GPUs, the total running requests,
$\nres G_{dp}$, stay at $C$, and communication drives the remaining increase. TP has the lowest median TPOT
because it shards weight reads, unlike DP (Eq.~\eqref{eq:decode-time}). For
decode-heavy (Fig.~\ref{fig:moe-tpot}b), TPOT changes little, decreasing slightly
through eight GPUs before increasing. Because of its long outputs, and because
$f_{\mathrm{mix}}$ is inversely proportional to the output length
(Eq.~\eqref{eq:fmix}), few of its steps carry a prefill chunk, so most decode
tokens run without prefill interference. Both trends match H3(b).

\begin{observation}[(MoE)]{obs:m4}
  TPOT increases with GPU count. For prefill-heavy workloads, it
  rises sharply as groups become demand-bound and more batches include prefill
  chunks. For decode-heavy workloads, it rises more gradually due to communication.
\end{observation}

\section{Discussion}
Most trends in our experiments follow from the regime, \emph{KV-bound} or
\emph{demand-bound}, set by the running requests per DP group,
$\nres=\min(D,\kvcap)$. Practitioners can determine the regime using our
performance model or by empirically measuring $\nres$. Once the regime is known,
the behavior of each metric with scale follows. We therefore organize our
guidance by deployment objective and regime.

\vspace{0.2cm}
\noindent\textbf{Throughput-oriented deployments.} Workloads such as GRPO
rollouts prioritize output throughput. Here, 

\vspace{0.1cm}
\noindent\emph{KV-bound (\oref{d1},\ref{obs:m1}).} Any parallelism degree that
increases KV capacity improves throughput for both dense and MoE models. DP for
dense models scales nearly linearly.

\vspace{0.1cm}
\noindent\emph{Demand-bound, dense (\oref{d1},\ref{obs:d2}).} Scaling with DP adds
no communication, but throughput gains are sublinear. Within each DP group, the
best model parallelism can change with DP scale. TP is preferable
to PP at low GPU counts, as PP does not reduce the weight-read cost. TP adds significant communication cost at high GPU counts.

\vspace{0.1cm}
\noindent\emph{Demand-bound, MoE (\oref{m1},\ref{obs:m2}).} With EP enabled,
additional GPUs add communication cost without increasing throughput. vLLM adds
padding overhead to DP compute when new requests keep arriving, in which case TP
is preferred. When all requests run at once (batch processing), DP wins.

\vspace{0.2cm}
\noindent\textbf{Interactive deployments.} Workloads such as chatbots prioritize
per-request latency.

\vspace{0.1cm}
\noindent\emph{KV-bound (\oref{d3},\ref{obs:d4},\ref{obs:m3},\ref{obs:m4}).} Adding
GPUs with any parallelism degree reduces queueing and thus TTFT. Each group,
however, then runs more requests per step, so TPOT can worsen.

\vspace{0.1cm}
\noindent\emph{Demand-bound, dense (\oref{d3},\ref{obs:d4}).} High PP lowers
median TTFT by pipelining prefill chunks, while high DP lowers P95 TTFT by
spreading requests that arrive together across groups. DP also lowers TPOT, as
each group runs fewer requests.

\vspace{0.1cm}
\noindent\emph{Demand-bound, MoE (\oref{m3}).} With EP enabled, TP lowers median
TTFT at low concurrency, as it shortens prefill, while
DP lowers P95 TTFT. When all requests arrive at once, the prefill wait keeps
TTFT high.

\section{Related Work}
\textbf{Empirical Studies of LLM Inference.} Several prior works empirically
study the performance of LLM inference across varying parallelism
configurations~\cite{xu2025characterizing,
  aminabadi2022deepspeedinferenceenablingefficient, singhania:cais26,
  pope2022efficiently, su2025seesaw,
  alvarez2025tensorparallelism, spector2025wholegpu,
Huang2024moeinference}. However, these studies are often limited to one- or two-node settings, smaller models, or a small number of parallelism configurations.
More recently, Arif et al.~\cite{arif2026inference} analyze the parallelism
search space with small and large models to derive performance insights. They
identify capacity as a constraint in DP, but limit evaluation to a single node.
In contrast, we conduct a systematic performance study for dense and MoE models
at scale on multi-node GPU supercomputers. We sweep the full TP/PP/DP/EP
parallelism space up to 64~GPUs and identify how different parallelism modes
interact with each other and impact performance metrics.

\textbf{Performance Modeling and Simulation Approaches.} Recent work explores
predicting LLM inference performance across parallelism schemes using
performance modeling~\cite{pope2022efficiently, isaevsc23} or advanced
simulators~\cite{vidur, LLMServingSim, LLMServingSim2}. Other studies use such
simulators or heuristics to select the best parallelism configuration that meets
SLOs~\cite{DistServe, Splitwise, AlphaServe, HelixServing}. Meta
researchers~\cite{metaMLSYS2026serve} calibrate their
simulator with small-scale experiments and investigate how
different parallelism schemes perform in large-scale
simulations. In contrast, we conduct our experiments on real
multi-node GPU clusters, and use our analytical model to 
explain the measured performance characteristics.

\section{Conclusion}
In this work, we present a large-scale characterization of multi-node LLM
inference on two TOP500 GPU-based supercomputers. Using vLLM, we benchmark
thousands of deployment configurations that combine TP, PP, DP, and EP for a
dense and an MoE model, across workloads, concurrencies, and GPU counts. To
explain the measured trends, we develop a performance model that classifies
deployments as KV-bound or demand-bound. Our model predicts how
throughput and latency
change as each parallelism degree scales. We distill our empirical observations,
along with explanations from our model and profiling results, into
guidance for selecting parallelization strategies for large-scale LLM
deployments.

\section*{Acknowledgment}
The authors thank Siddharth Singh for his guidance in designing the experimental
study for this work. This research used resources of the National Energy
Research Scientific Computing Center (NERSC), a U.S. Department of Energy Office
of Science User Facility, operated under Contract No. DE-AC02-05CH11231 using
NERSC award DDR-ERCAP0034262 and ALCC-ERCAP0034775. This work was supported by a
grant from the Swiss National Supercomputing Centre (CSCS) under project ID lp98
on Alps. The authors used AI tools (Claude Code~\cite{anthropic_claude_code} and
Codex~\cite{openai_codex}) for software development and as editorial tools for
the manuscript. These tools also helped develop and refine the mathematical
model in \S\ref{sec:model}. The authors reviewed all AI-assisted content and
take full responsibility for this submission.

\bibliographystyle{IEEEtran}
\bibliography{./bib/cite,./bib/pssg}

@misc{deepseekai2025r1,
  title         = {DeepSeek-R1: Incentivizing Reasoning Capability in LLMs via Reinforcement Learning},
  author        = {DeepSeek-AI},
  year          = {2025},
  eprint        = {2501.12948},
  archiveprefix = {arXiv},
  primaryclass  = {cs.CL},
  url           = {https://arxiv.org/abs/2501.12948}
}

@misc{grattafiori2024llama3herdmodels,
  title         = {The Llama 3 Herd of Models},
  author        = {Aaron Grattafiori and Abhimanyu Dubey and Abhinav Jauhri and others},
  year          = {2024},
  eprint        = {2407.21783},
  archiveprefix = {arXiv},
  primaryclass  = {cs.AI},
  url           = {https://arxiv.org/abs/2407.21783}
}

@misc{perlmutter,
  author       = {NERSC},
  title        = {Perlmutter System Architecture},
  year         = {},
  publisher    = {},
  journal      = {},
  howpublished = {\url{https://docs.nersc.gov/systems/perlmutter/architecture/}},
  commit       = {}
}

@misc{og-moe,
  doi       = {10.48550/ARXIV.1701.06538},
  url       = {https://arxiv.org/abs/1701.06538},
  author    = {Shazeer, Noam and Mirhoseini, Azalia and Maziarz, Krzysztof and Davis, Andy and Le, Quoc and Hinton, Geoffrey and Dean, Jeff},
  title     = {Outrageously Large Neural Networks: The Sparsely-Gated Mixture-of-Experts Layer},
  publisher = {arXiv},
  year      = {2017},
  copyright = {arXiv.org perpetual, non-exclusive license}
}

@misc{nsys,
  author       = {NVIDIA},
  title        = {NVIDIA Nsight Systems},
  year         = {},
  publisher    = {},
  journal      = {},
  howpublished = {\url{https://developer.nvidia.com/nsight-systems}},
  commit       = {}
}

@inproceedings{huang2019gpipe_nips,
  author    = {Huang, Yanping and Cheng, Youlong and Bapna, Ankur and Firat, Orhan and Chen, Dehao and Chen, Mia and Lee, HyoukJoong and Ngiam, Jiquan and Le, Quoc V and Wu, Yonghui and Chen, zhifeng},
  booktitle = {Advances in Neural Information Processing Systems},
  pages     = {},
  publisher = {Curran Associates, Inc.},
  title     = {{GPipe:} Efficient Training of Giant Neural Networks using Pipeline Parallelism},
  volume    = {32},
  year      = {2019}
}

@article{pytorchdist-vldb,
  author     = {Li, Shen and Zhao, Yanli and Varma, Rohan and Salpekar, Omkar and Noordhuis, Pieter and Li, Teng and Paszke, Adam and Smith, Jeff and Vaughan, Brian and Damania, Pritam and Chintala, Soumith},
  title      = {PyTorch Distributed: Experiences on Accelerating Data Parallel Training},
  year       = {2020},
  issue_date = {August 2020},
  publisher  = {VLDB Endowment},
  volume     = {13},
  number     = {12},
  issn       = {2150-8097},
  url        = {https://doi.org/10.14778/3415478.3415530},
  doi        = {10.14778/3415478.3415530},
  journal    = {Proc. VLDB Endow.},
  month      = aug,
  pages      = {3005–3018},
  numpages   = {14}
}

@techreport{megatronlm,
  title         = {Megatron-LM: Training Multi-Billion Parameter Language Models Using Model Parallelism},
  author        = {Mohammad Shoeybi and Mostofa Patwary and Raul Puri and Patrick LeGresley and Jared Casper and Bryan Catanzaro},
  year          = {2020},
  eprint        = {1909.08053},
  archiveprefix = {arXiv},
  primaryclass  = {cs.CL},
  url           = {https://doi.org/10.48550/arXiv.1909.08053}
}

@misc{vaswaniTransformer,
  title         = {Attention Is All You Need},
  author        = {Ashish Vaswani and Noam Shazeer and Niki Parmar and Jakob Uszkoreit and Llion Jones and Aidan N. Gomez and Lukasz Kaiser and Illia Polosukhin},
  year          = {2017},
  eprint        = {1706.03762},
  archiveprefix = {arXiv},
  primaryclass  = {cs.CL}
}

@inproceedings{yin2023forge,
  author    = {Yin, Junqi and Dash, Sajal and Wang, Feiyi and Shankar, Mallikarjun},
  title     = {FORGE: Pre-Training Open Foundation Models for Science},
  year      = {2023},
  isbn      = {9798400701092},
  publisher = {Association for Computing Machinery},
  address   = {New York, NY, USA},
  doi       = {10.1145/3581784.3613215},
  booktitle = {Proceedings of the International Conference for High Performance Computing, Networking, Storage and Analysis},
  articleno = {81},
  numpages  = {13},
  location  = {<conf-loc>, <city>Denver</city>, <state>CO</state>, <country>USA</country>, </conf-loc>},
  series    = {SC '23}
}

@misc{pope2022efficiently,
  title         = {Efficiently Scaling Transformer Inference},
  author        = {Reiner Pope and Sholto Douglas and Aakanksha Chowdhery and Jacob Devlin and James Bradbury and Anselm Levskaya and Jonathan Heek and Kefan Xiao and Shivani Agrawal and Jeff Dean},
  year          = {2022},
  eprint        = {2211.05102},
  archiveprefix = {arXiv},
  primaryclass  = {cs.LG}
}

@misc{ainslie2023gqa,
  title         = {GQA: Training Generalized Multi-Query Transformer Models from Multi-Head Checkpoints},
  author        = {Joshua Ainslie and James Lee-Thorp and Michiel de Jong and Yury Zemlyanskiy and Federico Lebrón and Sumit Sanghai},
  year          = {2023},
  eprint        = {2305.13245},
  archiveprefix = {arXiv},
  primaryclass  = {cs.CL}
}

@inproceedings{woosuk2023vllm,
  title     = {Efficient Memory Management for Large Language Model Serving with PagedAttention},
  author    = {Woosuk Kwon and Zhuohan Li and Siyuan Zhuang and Ying Sheng and Lianmin Zheng and Cody Hao Yu and Joseph E. Gonzalez and Hao Zhang and Ion Stoica},
  booktitle = {Proceedings of the ACM SIGOPS 29th Symposium on Operating Systems Principles},
  year      = {2023}
}

@inproceedings{slingshot,
  title        = {An in-depth analysis of the slingshot interconnect},
  author       = {De Sensi, Daniele and Di Girolamo, Salvatore and McMahon, Kim H and Roweth, Duncan and Hoefler, Torsten},
  booktitle    = {SC20: International Conference for High Performance Computing, Networking, Storage and Analysis},
  pages        = {1--14},
  year         = {2020},
  organization = {IEEE}
}

@misc{grpo,
      title={DeepSeekMath: Pushing the Limits of Mathematical Reasoning in Open Language Models},
      author={Zhihong Shao and Peiyi Wang and Qihao Zhu and Runxin Xu and Junxiao Song and Xiao Bi and Haowei Zhang and Mingchuan Zhang and Y. K. Li and Y. Wu and Daya Guo},
      year={2024},
      eprint={2402.03300},
      archivePrefix={arXiv},
      primaryClass={cs.CL},
      url={https://arxiv.org/abs/2402.03300},
}

@misc{alps,
  author       = {CSCS},
  title        = {Alps System Architecture},
  howpublished = {\url{https://www.cscs.ch/computers/alps}},
}

@misc{yuan2024llm,
      title={LLM Inference Unveiled: Survey and Roofline Model Insights},
      author={Zhihang Yuan and Yuzhang Shang and Yang Zhou and Zhen Dong and Chenhao Xue and Bingzhe Wu and Zhikai Li and Qingyi Gu and Yong Jae Lee and Yan Yan and Beidi Chen and Guangyu Sun and Kurt Keutzer},
      year={2024},
      eprint={2402.16363},
      archivePrefix={arXiv},
      primaryClass={cs.CL}
}

@article{openai2024openaio1card,
    title={Openai o1 system card},
    author={Jaech, Aaron and Kalai, Adam and Lerer, Adam and Richardson, Adam and El-Kishky, Ahmed and Low, Aiden and Helyar, Alec and Madry, Aleksander and Beutel, Alex and Carney, Alex and others},
    journal={arXiv preprint arXiv:2412.16720},
    year={2024}
}

@inproceedings{aminabadi2022deepspeedinferenceenablingefficient,
    title={Deepspeed-inference: enabling efficient inference of transformer models at unprecedented scale},
    author={Aminabadi, Reza Yazdani and Rajbhandari, Samyam and Awan, Ammar Ahmad and Li, Cheng and Li, Du and Zheng, Elton and Ruwase, Olatunji and Smith, Shaden and Zhang, Minjia and Rasley, Jeff and others},
    booktitle={SC22: International Conference for High Performance Computing, Networking, Storage and Analysis},
    pages={1--15},
    year={2022},
    organization={IEEE}
}

@article{sglang,
    title={Sglang: Efficient execution of structured language model programs},
    author={Zheng, Lianmin and Yin, Liangsheng and Xie, Zhiqiang and Sun, Chuyue Livia and Huang, Jeff and Yu, Cody Hao and Cao, Shiyi and Kozyrakis, Christos and Stoica, Ion and Gonzalez, Joseph E and others},
    journal={Advances in neural information processing systems},
    volume={37},
    pages={62557--62583},
    year={2024}
}

@article{alvarez2025tensorparallelism,
  title        = {Analyzing the Impact of Tensor Parallelism Configurations on {LLM} Inference Performance},
  author       = {Alvarez, Eduardo},
  howpublished = {AMD ROCm Blogs},
  year         = {2025},
  month        = mar,
  url          = {https://rocm.blogs.amd.com/artificial-intelligence/tensor-parallelism/README.html}
}

@article{xu2025characterizing,
  title={Characterizing Communication Patterns in Distributed Large Language Model Inference},
  author={Xu, Lang and Suresh, Kaushik Kandadi and Anthony, Quentin and Alnaasan, Nawras and Panda, Dhabaleswar K},
  journal={arXiv preprint arXiv:2507.14392},
  year={2025}
}

@article{su2025seesaw,
  title={Seesaw: High-throughput llm inference via model re-sharding},
  author={Su, Qidong and Zhao, Wei and Li, Xin and Andoorveedu, Muralidhar and Jiang, Chenhao and Zhu, Zhanda and Song, Kevin and Giannoula, Christina and Pekhimenko, Gennady},
  journal={arXiv preprint arXiv:2503.06433},
  year={2025}
}

@misc{spector2025wholegpu,
  author       = {Benjamin Spector and Jordan Juravsky and Stuart Sul and Dylan Lim and Owen Dugan and Simran Arora and Chris R{\'e}},
  title        = {{We Bought the Whole GPU, So We're Damn Well Going to Use the Whole GPU}},
  year         = {2025},
  month        = {sep},
  day          = {28},
  url          = {https://hazyresearch.stanford.edu/blog/2025-09-28-tp-llama-main},
  note         = {Hazy Research Blog},
  urldate      = {2025-10-30}
}

@article{thakur2005optimization,
  title={Optimization of collective communication operations in MPICH},
  author={Thakur, Rajeev and Rabenseifner, Rolf and Gropp, William},
  journal={The International Journal of High Performance Computing Applications},
  volume={19},
  number={1},
  pages={49--66},
  year={2005},
  publisher={Sage Publications Sage CA: Thousand Oaks, CA},
  url={https://doi.org/10.1177/1094342005051521}
}

@inproceedings {yu2022orca,
author = {Gyeong-In Yu and Joo Seong Jeong and Geon-Woo Kim and Soojeong Kim and Byung-Gon Chun},
title = {Orca: A Distributed Serving System for {Transformer-Based} Generative Models},
booktitle = {16th USENIX Symposium on Operating Systems Design and Implementation (OSDI 22)},
year = {2022},
isbn = {978-1-939133-28-1},
address = {Carlsbad, CA},
pages = {521--538},
url = {https://www.usenix.org/conference/osdi22/presentation/yu},
publisher = {USENIX Association},
month = jul
}

@inproceedings{wang2025burstgpt,
  title={Burstgpt: A real-world workload dataset to optimize llm serving systems},
  author={Wang, Yuxin and Chen, Yuhan and Li, Zeyu and Kang, Xueze and Fang, Yuchu and Zhou, Yeju and Zheng, Yang and Tang, Zhenheng and He, Xin and Guo, Rui and others},
  booktitle={Proceedings of the 31st ACM SIGKDD Conference on Knowledge Discovery and Data Mining V. 2},
  pages={5831--5841},
  year={2025}
}

@misc{vllm-benchmarking,
    author       = {vLLM },
    title        = {vLLM Benchmark CLI},
    year         = {2023},
    publisher    = {},
    journal      = {},
    howpublished = {\url{https://docs.vllm.ai/en/stable/benchmarking/cli/}},
    commit       = {}
}

@misc{openai_codex,
  author = {{OpenAI}},
  title  = {Codex},
  year   = {2026},
  url    = {https://openai.com/codex/},
  note   = {Accessed 2026-04-07}
}

@misc{anthropic_claude_code,
  author = {{Anthropic}},
  title  = {{Claude Code}},
  year   = {2026},
  url    = {https://claude.com/product/claude-code},
  note   = {Accessed 2026-10-09}
}

@article{agarwal2025gpt,
  title={gpt-oss-120b \& gpt-oss-20b model card},
  author={Agarwal, Sandhini and Ahmad, Lama and Ai, Jason and Altman, Sam and Applebaum, Andy and Arbus, Edwin and Arora, Rahul K and Bai, Yu and Baker, Bowen and Bao, Haiming and others},
  journal={arXiv preprint arXiv:2508.10925},
  year={2025}
}

@misc{deepep2025,
      title={DeepEP: an efficient expert-parallel communication library},
      author={Chenggang Zhao and Shangyan Zhou and Liyue Zhang and Chengqi Deng and Zhean Xu and Yuxuan Liu and Kuai Yu and Jiashi Li and Liang Zhao},
      year={2025},
      publisher = {GitHub},
      howpublished = {\url{https://github.com/deepseek-ai/DeepEP}},
}

@article{little1961proof,
author = {Little, John D. C.},
title = {A Proof for the Queuing Formula: L = $\lambda$W},
journal = {Operations Research},
volume = {9},
number = {3},
pages = {383-387},
year = {1961},
doi = {10.1287/opre.9.3.383},
}

@inproceedings {agrawal2024sarathi,
author = {Amey Agrawal and Nitin Kedia and Ashish Panwar and Jayashree Mohan and Nipun Kwatra and Bhargav Gulavani and Alexey Tumanov and Ramachandran Ramjee},
title = {Taming {Throughput-Latency} Tradeoff in {LLM} Inference with {Sarathi-Serve}},
booktitle = {18th USENIX Symposium on Operating Systems Design and Implementation (OSDI 24)},
year = {2024},
isbn = {978-1-939133-40-3},
address = {Santa Clara, CA},
pages = {117--134},
url = {https://www.usenix.org/conference/osdi24/presentation/agrawal},
publisher = {USENIX Association},
month = jul
}

@inproceedings{demoura2008z3,
  title={{Z3}: An Efficient {SMT} Solver},
  author={de Moura, Leonardo and Bj{\o}rner, Nikolaj},
  booktitle={Tools and Algorithms for the Construction and Analysis of Systems (TACAS)},
  pages={337--340},
  year={2008},
  publisher={Springer}
}

@article{meurer2017sympy,
  title={{SymPy}: Symbolic Computing in {Python}},
  author={Meurer, Aaron and Smith, Christopher P. and Paprocki, Mateusz and others},
  journal={PeerJ Computer Science},
  volume={3},
  pages={e103},
  year={2017}
}

@misc{inference-x,
  title={InferenceMAX™: Open Source Inference Benchmarking},
  author={Semianalysis},
  year={2025},
  url={https://newsletter.semianalysis.com/p/inferencemax-open-source-inference},
  howpublished = {\url{https://newsletter.semianalysis.com/p/inferencemax-open-source-inference}},
}

@software{aws-ofi-nccl,
  title        = {{AWS OFI NCCL}},
  author       = {{Amazon Web Services}},
  year         = {},
  journal      = {GitHub repository},
  publisher    = {GitHub},
  howpublished = {\url{https://github.com/aws/aws-ofi-nccl}}
}

@article{blakeman2025nvidia,
  title={Nvidia nemotron 3: Efficient and open intelligence},
  author={Blakeman, Aaron and Grattafiori, Aaron and Basant, Aarti and Gupta, Abhibha and Khattar, Abhinav and Renduchintala, Adi and Vavre, Aditya and Shukla, Akanksha and Bercovich, Akhiad and Ficek, Aleksander and others},
  journal={arXiv preprint arXiv:2512.20856},
  year={2025}
}

@article{team2026kimi,
  title={{Kimi K3}: Open Frontier Intelligence},
  author={{Kimi Team} and Bai, Tongtong and Bai, Yifan and Bao, Yiping and Cai, Jianfeng and Cai, Xinyuan and Cao, Peizhou and Cao, Yuxuan and Chai, Ziwei and Charles, Y and others},
  journal={arXiv preprint arXiv:2607.24653},
  year={2026}
}

@article{xu2026deepseek,
  title={{DeepSeek-V4}: Towards Highly Efficient Million-Token Context Intelligence},
  author={Xu, Anyi and Lin, Bangcai and Xue, Bing and Wang, Bingxuan and Xu, Bingzheng and Wu, Bochao and Zhang, Bowei and Lin, Chaofan and Dong, Chen and Ling, Chenchen and others},
  journal={arXiv preprint arXiv:2606.19348},
  year={2026}
}

@misc{vllm-multinode,
    author       = {{vLLM Team}},
    title        = {Parallelism and Scaling},
    year         = {2026},
    publisher    = {},
    journal      = {},
    url          = {https://docs.vllm.ai/en/stable/serving/parallelism\_scaling/},
    commit       = {}
}

@inproceedings {AlphaServe,
    author = {Zhuohan Li and Lianmin Zheng and Yinmin Zhong and Vincent Liu and Ying Sheng and Xin Jin and Yanping Huang and Zhifeng Chen and Hao Zhang and Joseph E. Gonzalez and Ion Stoica},
    title = {{AlpaServe}: Statistical Multiplexing with Model Parallelism for Deep Learning Serving},
    booktitle = {17th USENIX Symposium on Operating Systems Design and Implementation (OSDI 23)},
    year = {2023},
    isbn = {978-1-939133-34-2},
    address = {Boston, MA},
    pages = {663--679},
    url = {https://www.usenix.org/conference/osdi23/presentation/li-zhouhan},
    publisher = {USENIX Association},
    month = jul
}

@INPROCEEDINGS{arif2026inference,
        author={Arif, Moiz and Maurya, Avinash and Vazhkudai, Sudharshan and Nicolae, Bogdan},
        booktitle={2026 ACM/IEEE 53rd Annual International Symposium on Computer Architecture (ISCA)},
        title={Understanding Inference Scaling for LLMS: Bottlenecks, Trade-Offs, and Performance Principles},
        year={2026},
        volume={},
        number={},
        pages={1070-1083},
        doi={10.1109/ISCA66397.2026.00084}}

@inproceedings {DistServe,
                author = {Yinmin Zhong and Shengyu Liu and Junda Chen and Jianbo Hu and Yibo Zhu and Xuanzhe Liu and Xin Jin and Hao Zhang},
                title = {{DistServe}: Disaggregating Prefill and Decoding for Goodput-optimized Large Language Model Serving},
                booktitle = {18th USENIX Symposium on Operating Systems Design and Implementation (OSDI 24)},
                year = {2024},
                isbn = {978-1-939133-40-3},
                address = {Santa Clara, CA},
                pages = {193--210},
                url = {https://www.usenix.org/conference/osdi24/presentation/zhong-yinmin},
                publisher = {USENIX Association},
                month = jul
            }

@inproceedings{HelixServing,
    author = {Mei, Yixuan and Zhuang, Yonghao and Miao, Xupeng and Yang, Juncheng and Jia, Zhihao and Vinayak, Rashmi},
    title = {Helix: Serving Large Language Models over Heterogeneous GPUs and Network via Max-Flow},
    year = {2025},
    isbn = {9798400706981},
    publisher = {Association for Computing Machinery},
    address = {New York, NY, USA},
    url = {https://doi.org/10.1145/3669940.3707215},
    doi = {10.1145/3669940.3707215},
    booktitle = {Proceedings of the 30th ACM International Conference on Architectural Support for Programming Languages and Operating Systems, Volume 1},
    pages = {586–602},
    numpages = {17},
    location = {Rotterdam, Netherlands},
    series = {ASPLOS '25}
}

@inproceedings{Huang2024moeinference,
    author = {Huang, Haiyang and Ardalani, Newsha and Sun, Anna and Ke, Liu and Lee, Hsien-Hsin S. and Bhosale, Shruti and Wu, Carole-Jean and Lee, Benjamin},
    booktitle = {Advances in Neural Information Processing Systems},
    doi = {10.52202/079017-2670},
    editor = {A. Globerson and L. Mackey and D. Belgrave and A. Fan and U. Paquet and J. Tomczak and C. Zhang},
    pages = {84033--84059},
    publisher = {Curran Associates, Inc.},
    title = {Toward Efficient Inference for Mixture of Experts},
    volume = {37},
    year = {2024}
}

@inproceedings{isaevsc23,
    author = {Isaev, Mikhail and Mcdonald, Nic and Dennison, Larry and Vuduc, Richard},
    title = {Calculon: a methodology and tool for high-level co-design of systems and large language models},
    year = {2023},
    isbn = {9798400701092},
    publisher = {Association for Computing Machinery},
    address = {New York, NY, USA},
    url = {https://doi.org/10.1145/3581784.3607102},
    doi = {10.1145/3581784.3607102},
    booktitle = {Proceedings of the International Conference for High Performance Computing, Networking, Storage and Analysis},
    articleno = {71},
    numpages = {14},
    location = {Denver, CO, USA},
    series = {SC '23}
}

@INPROCEEDINGS{LLMServingSim,
    author={Cho, Jaehong and Kim, Minsu and Choi, Hyunmin and Heo, Guseul and Park, Jongse},
    booktitle={2024 IEEE International Symposium on Workload Characterization (IISWC)},
    title={{LLMServingSim: A HW/SW Co-Simulation Infrastructure for LLM Inference Serving
        at Scale}},
    year={2024},
    pages={15-29},
    doi={10.1109/IISWC63097.2024.00012}
}

@INPROCEEDINGS{LLMServingSim2,
    author={Cho, Jaehong and Choi, Hyunmin and Heo, Guseul and Park, Jongse},
    booktitle={2026 IEEE International Symposium on Performance Analysis of Systems and Software (ISPASS)},
    title={{LLMServingSim 2.0: A Unified Simulator for Heterogeneous and Disaggregated LLM Serving Infrastructure}},
    year={2026},
    pages={1-14},
    doi={10.1109/ISPASS69572.2026.00012}
}

@inproceedings{metaMLSYS2026serve,
    author = {Cho, Sung Min and Lee, Jaewon and Tang, Chunqiang and Lee, Yejin and Jeong, Geonhwa and Agape, Anca and Batura, Scott and Boivin, Vincent and Chen, Stephen and Chen, Renfei and Chen, Sijia and Cui, Yan and Davis, Bradley and Deng, Zhaoxia and Egebo, Nick and El-Haraty, Emad and Estienne, Sebastien and Fang, Lu and Fromm, Josh and Ganapathy, Raj and Goswami, Vedanuj and Guo, Leo and Hu, Ye and Hua, Chenheli and Huang, Jianyu and Ibrahim, Aya and Jagannath, Niranjan and Jia, Hongyi and Kim, Changkyu and Li, Shikai and Liu, Brandon and Liu, Jiawen and Mathews, Ajit and Meng, Xiaozhu and Mihailescu, Vlad Tiberiu and Nagpal, Amit and Naumov, Maxim and Ostrowski, Michal and Ouyang, Jialin and Park, Jason and Pumma, Sarunya and Qi, Ye and Qi, Zixi and Reizenstein, Jeremy and Saha, Rajasi and Santhanam, Nandhini and Shu, Zhan and Silva, Ruan and Sizov, Grigory and Swenson, Jon Maltiel and Taylor, Brandon and Thi, Chris and Victoria, Adolfo and Wang, Yunfan and Wang, Pengchao and Wang, Wenchen and Wang, Xiaodong and Wasti, Bram and Xu, Wei and Yang, Qirui and Yang, Jingyi and Yuen, Hector and Zhang, Zhengyuan and Zhang, Jing and Zhen, Jenny and Zhou, Yanjun},
    booktitle = {Proceedings of Machine Learning and Systems},
    editor = {A. Chowdhery and Z. Jia},
    pages = {1415--1430},
    publisher = {MLSys},
    title = {Optimizing Deployment Configurations for LLM Inference},
    volume = {8},
    year = {2026}
}

@inproceedings{Splitwise,
    author = {Patel, Pratyush and Choukse, Esha and Zhang, Chaojie and Shah, Aashaka and Goiri, {\'I}{\~n}igo and Maleki, Saeed and Bianchini, Ricardo},
    title = {Splitwise: Efficient Generative LLM Inference Using Phase Splitting},
    year = {2025},
    isbn = {9798350326581},
    publisher = {IEEE Press},
    url = {https://doi.org/10.1109/ISCA59077.2024.00019},
    doi = {10.1109/ISCA59077.2024.00019},
    booktitle = {Proceedings of the 51st Annual International Symposium on Computer Architecture},
    pages = {118–132},
    numpages = {15},
    location = {Buenos Aires, Argentina},
    series = {ISCA '24}
}

@inproceedings{vidur,
    author = {Agrawal, Amey and Kedia, Nitin and Mohan, Jayashree and Panwar, Ashish and Kwatra, Nipun and Gulavani, Bhargav S. and Ramjee, Ramachandran and Tumanov, Alexey},
    booktitle = {Proceedings of Machine Learning and Systems},
    editor = {P. Gibbons and G. Pekhimenko and C. De Sa},
    pages = {351--366},
    title = {VIDUR: A LARGE-SCALE SIMULATION FRAMEWORK FOR LLM INFERENCE},
    url = {https://proceedings.mlsys.org/paper\_files/paper/2024/file/b74a8de47d2b3c928360e0a011f48351-Paper-Conference.pdf},
    volume = {6},
    year = {2024}
}

@inproceedings{schroeder2006open,
  author = {Schroeder, Bianca and Wierman, Adam and Harchol-Balter, Mor},
  title = {Open versus closed: a cautionary tale},
  year = {2006},
  publisher = {USENIX Association},
  address = {USA},
  booktitle = {Proceedings of the 3rd Conference on Networked Systems Design \& Implementation - Volume 3},
  pages = {18},
  numpages = {1},
  location = {San Jose, CA},
  series = {NSDI'06},
  doi = {10.5555/1267680.1267698}
}

@inproceedings{singh:ics2023,
author = {Singh, Siddharth and Ruwase, Olatunji and Awan, Ammar Ahmad and Rajbhandari, Samyam and He, Yuxiong and Bhatele, Abhinav},
title = {A Hybrid Tensor-Expert-Data Parallelism Approach to Optimize Mixture-of-Experts Training},
year = {2023},
isbn = {9798400700569},
publisher = {Association for Computing Machinery},
address = {New York, NY, USA},
url = {https://doi.org/10.1145/3577193.3593704},
doi = {10.1145/3577193.3593704},
booktitle = {Proceedings of the 37th International Conference on Supercomputing},
pages = {203–214},
numpages = {12},
location = {Orlando, FL, USA},
series = {ICS '23}
}

@inproceedings{singhania:cais26,
author = {Singhania, Prajwal and Singh, Siddharth and Hough, Lannie Dalton and Srivastava, Akarsh and Menon, Harshitha and Jekel, Charles Fredrick and Bhatele, Abhinav},
title = {Understanding and Improving Communication Performance in Multi-node LLM Inference},
year = {2026},
isbn = {9798400724152},
publisher = {Association for Computing Machinery},
address = {New York, NY, USA},
url = {https://doi.org/10.1145/3786335.3813165},
doi = {10.1145/3786335.3813165},
booktitle = {Proceedings of the ACM Conference on AI and Agentic Systems},
pages = {1070–1083},
numpages = {14},
location = {San Jose, CA, USA},
series = {CAIS '26}
}

\end{document}